\documentclass[%
 reprint,
superscriptaddress,
 amsmath,amssymb,
 aps,
]{revtex4-2}

\usepackage{graphicx}
\usepackage{dcolumn}
\usepackage{bm}
\usepackage{hyperref}

\usepackage{caption} 

\usepackage{makecell}
\usepackage{subfig}

\usepackage{tikz}
\newcommand*\circled[1]{%
  \negthickspace
  \tikz[baseline=(char.base)]{
    \node (char) [inner sep=2pt] {$#1$};
    \def\radius{7pt}
    \draw[line width=0.5pt, shift={(char.center)}]
      (0,0) circle (\radius);
    \fill[shift={(char.center)}] (90:\radius) circle (0.8pt);
  }%
  \negthickspace
}

\newcommand*\arcircle[1]{%
  \negthickspace\tikz[baseline=(char.base)]{
    \node (char) [inner sep=2pt] {$#1$};
    \def\radius{7pt}
    \def\Astart{115}
    \def\Aend{425}
    \draw[line width=0.5pt, shift={(char.center)}]
      (\Astart:\radius)
      arc[start angle=\Astart, end angle=\Aend, radius=\radius];
    \fill[shift={(char.center)}] (\Astart:\radius) circle (0.8pt);
    \fill[shift={(char.center)}] (\Aend:\radius)   circle (0.8pt);
  }
  \negthickspace
}

\newtheorem{definition}{Definition}[section]

\begin{document}

\preprint{APS/123-QED}

\title{Topological Origins of the Entanglement Length in Linear Polymers}

\author{Kasturi Barkataki}
\affiliation{School of Physics and Astronomy, University of Edinburgh, Peter Guthrie Tait Road, Edinburgh, EH9 3FD, UK}
\author{Yunqi Li}
\affiliation{School of Mathematical and
Statistical Sciences, Arizona State University, Tempe, AZ
85281, USA}
\author{Benjamin Aspinall}
\affiliation{School of Engineering, Arizona State University, Tempe, AZ
85281, USA}
\author{Eleni Panagiotou}
\affiliation{School of Mathematical and
Statistical Sciences, Arizona State University, Tempe, AZ
85281, USA}

\date{\today}

\begin{abstract}
Polymer entanglement plays a central role in determining the dynamics and rheology of materials. Its microscopic origins however remain challenging to understand, partially due to the lack of meaningful quantitative approaches to account for the interplay of local topological constraints and the global polymer chain conformational complexity. Using molecular dynamics simulations of coarse-grained linear polymers in a melt, we develop a quantitative topological framework for measuring the single chain, pairwise and triple-chain entanglement and its relation to the entanglement length, a key parameter in describing polymer rheology. Our method is based on the Jones polynomial, the second Vassiliev measure, the Gauss linking integral, and the Milnor triple-linking measure, all of which are evaluated directly on linear polymers. We show that topological complexity at all levels grows systematically with molecular weight with a distinct hierarchy showcasing single and triple linking as more relevant to polymer entanglement effects. In particular, we find a topological transition at $N_e \approx 90$  (the entanglement length) which signals the appearance of highly complex chain conformations analogous to classical knots and the emergence of a rare special type of triple linking. We find that knotting becomes tighter with molecular weight, with trefoil knots occupying a progressively smaller fraction of the polymer contour while retaining an approximately constant knot length, equal to $N_e$.  These results suggest that the emergence of the entangled regime in linear polymers is accompanied by topological organization across multiple levels, extending beyond pairwise interaction (contacts) of chains alone.
\begin{description}
\item[Keywords] Polymer, Knots, Topology, Entanglement
\end{description}
\end{abstract}

\maketitle


\section{Introduction}\label{Intro}

Polymers are macromolecules that cannot pass through themselves or one another, imposing obstacles to their movement that cause entanglement effects in polymer melts. It has long been suggested that polymer entanglement is related to topological entanglement \cite{Edwards1967,Edwards1968}, but this relation has not been fully explored. This is in part due to the fact that it has been impossible to rigorously define topological entanglement for linear polymers. In this manuscript we employ novel methods from mathematical topology to rigorously analyze the single, pairwise and triple-chain entanglement of linear polymers in a melt. 

The dynamics of polymer melts are described by the tube model, in which, entanglement is understood as an array of obstacles which impose constraints to the motion of a chain in the melt \cite{Edwards1967,Edwards1968,Rubinstein2003,Likhtman2002,DeGennes1974,Doi1986,anogiannakis2012microscopic, svaneborg2023multiscale}. Despite its success, the tube model is not a complete microscopic description of entanglement and requires several refinements, including contour-length fluctuations, constraint release, and dynamic tube dilation, to account for observed rheological behavior \cite{Rubinstein2003,Masubuchi2019,Shchetnikava2019,Stephanou2019,Doi1981,Doi1983,Cloizeaux1990,Cloizeaux1993,Liu2006,Milner1998, dietz2022validation, hoy2020unified,wang2026topological}.  The entanglement length, $N_e$, is a central quantity in polymer physics and a key parameter in the tube model,  marking the crossover from Rouse-like to entangled dynamics \cite{fetters1994connection, fetters1999packing, kroger2000rheological}. A widely used framework for quantifying entanglement in polymer melts is by reducing the constituent chains to their primitive paths (such as PPA, primitive path analysis \cite{everaers2004rheology}, the Z1 algorithm \cite{kroger2005shortest,kroger2023z1+} and the CReTA (Contour Reduction Topological Analysis) algorithm \cite{tzoumanekas2006topological}). These approaches provide a useful coarse-grained description of the entanglement network and enable the estimation of the entanglement length. Interestingly, topological constraint-based analyses typically yield an entanglement length that is approximately half the rheological estimate of the entanglement length \cite{everaers2012topological,Panagiotou2013b,everaers2004rheology,ubertini2023topological}. Although these methods are very useful to extract information relevant to the tube model, they treat entanglement as discrete pairwise contacts which do not account for the global single and multi-chain topology of polymer conformations. This motivates the development of complementary knot-theoretic approaches that provide a global topological description of polymer entanglement. 


Knot theory based approaches to understand polymer entanglement have so far been relevant mostly for ring polymers. Indeed, it is well established that the probability of non-trivial knotting in self-avoiding polygons (modeling ring polymers), as well as the knot complexity increases rapidly with chain length, while the probability of remaining unknotted decreases almost exponentially \cite{frisch1961chemical, delbruck1962mathematical, pippenger1989knots, sumners1988knots, diao1994random,deguchi1997universality, cantarella2016knot}. Furthermore, knot probabilities, characteristic knotting lengths, knot localization, and the effects of confinement in self avoiding random walks, equilateral random polygons and ring polymers have been studied \cite{mansfield1994there, rawdon2015subknots, katritch2000tightness, tsurusaki1995fractions, xiong2021knot, zhang2020can, schmitt2026polymer, rosa2011structure, neophytou2022topological}. Topology of ring polymers has also shown that knotting and topological hindrance are closely connected to polymer entanglement and glassy dynamics  \cite{Foteinopoulou2008,Laso2009,Foteinopoulou2015,michieletto2016topologically,Dai2015,Kuei2015}.  In particular, knot and link statistics have been proposed as predictors of the entanglement length and entanglement density in ring polymer systems \cite{Qin2011,ubertini2023topological}. However, entanglement effects are present not only in other architectures, such as linear chains, but even for unlinked ring polymers \cite{michieletto2016topologically, micheletti2025geometric, smrek2020active,Parisi2021,Halverson2014,Ghobadpour2025,Rosa2014}.


Conventional tools from knot theory apply only to closed curves (rings) \cite{adams2004knot,Kauffman1990,Jones1985}.  Consequently, many topological studies of linear polymers have focused on employing closure schemes that connect the ends (or parts) of a linear chain to form a closed loop that can be associated to a knot \cite{mansfield1994there, rawdon2015subknots, virnau2006intricate,millett2010knots, rawdon2015subknots, sleiman2022geometric}. This can be very useful, as evidenced by recent self-assembly Monte Carlo simulations of giant polymer melts (molecular weight, $N \approx 10^5$) indicate that entanglements take the form of spatially localized prime knots separated by extended unentangled segments rather than a global entangled configuration \cite{fornasa2026self}. 
Similar to approximating a linear chain by a dominant knot, linear chains have also been approximated by a dominant knotoid (open arc diagram) in an effort to classify their complexity \cite{alexander2017proteins,goundaroulis2017topological, goundaroulis2019systematic}. 
Recent methods in knot theory enable a shift of focus from classification of linear chains to a single knot (or knotoid) type to a quantitative topological complexity description of their conformational complexity \cite{Gauss1877,Panagiotou2020a,Panagiotou2021a,Barkataki2022,Barkataki2024_virtual}. These novel metrics capture the complexity of any polymer chain independently of whether it is knotted or not in a continuous landscape of conformations. Namely, these metrics vary continuously with the curve coordinates, providing a natural framework for quantifying topological entanglement in a single parameter, as well as tracking the evolution of entanglement. 


In this manuscript, we combine coarse-grained molecular dynamics (MD) simulations of polymer melts  \cite{Panagiotou2013b} with a set of topological metrics of linear polymer complexity for the first time. Namely, we use the Jones polynomial, the second Vassiliev measure, the Gauss linking integral, and the Milnor triple-linking measure of open curves in 3-space \cite{Barkataki2022,Panagiotou2021a,windy}, all of which are applied directly on polymer conformations without any pre-processing.  The Gauss linking integral (linking and writhe) has been successful in measuring entanglement of linear polymers  \cite{Gauss1877,Panagiotou2010,Panagiotou2013b,Panagiotou2014,Panagiotou2019,Ahmad2019}. However, linking and writhe primarily quantify pairwise winding and geometric self-entanglement, providing only a partial description of the topological complexity of linear chains. We employ for the first time the Jones polynomial of open curves in combination with the second Vassiliev measure to accurately quantify self-entanglement topological complexity and also the Milnor measure to quantify triple linking that cannot be captured by pairwise linking numbers. Our results reveal an increase of single, pairwise and triple entanglement with molecular weight. Interestingly, a change to a faster growth rate of single and triple topological entanglement coincides with the rheological entanglement length. Such a change is not observed for the pairwise linking number. Moreover, our results reveal increasing knot tightness with molecular weight, as trefoil knots, which are the most prevalent tight knots in the systems studied, remain confined to an approximately constant contour length, which coincides with the rheological entanglement length. Furthermore, we investigate the diversity of the topological landscape of single polymer chains through the spectrum of knotoid classes observed under projection.  These findings suggest that polymer entanglement effects are associated with topological organization at multiple levels, not just through pairwise constraints (inter-chain contacts). Single chain topological complexity emerges as the primary microscopic signature of rheological transitions related to entanglement in linear polymers, accompanied by the appearance of a rare special type of triple linking. 

The paper is organized as follows: Section \ref{sec:methods} describes the topological measures for open curves used to quantify entanglement in linear polymers. Section \ref{Res} presents the main results of this work, namely, the hierarchical growth of entanglement across multiple levels, the increasing localization and tightness of entanglement, and the diversity of the topological landscape of single chains, with respect to molecular weight of linear polymers in a melt. Section \ref{Dis} discusses the conclusions and the future prospects of this study.

\section{Methods}
\label{sec:methods}

\begin{table*}[ht] 
\centering 
\setlength{\tabcolsep}{20pt} 
\renewcommand{\arraystretch}{1.8} 
\begin{tabular}{ccc} 
\includegraphics[width=0.10\textwidth]{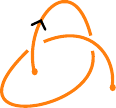} & \includegraphics[width=0.08\textwidth]{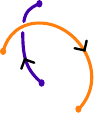} & \includegraphics[width=0.11\textwidth]{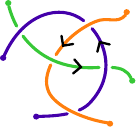} \\ \shortstack[c]{$v_2 = 1/2$\\$f_K(t) = -t^{-5/2}+t^{-3/2}+t^{-1}$} & \shortstack[c]{$lk = 1/2$\\$f_K(t) = -t^{1/2}-t$} & \shortstack[c]{$\hat{\mu} = -1/3$\\$f_K(t) = -t^{-3}+3t^{-2}+2t^{-3/2}-2t^{-1}$\\$-2t^{-1/2}+2+3t^{1/2}-t^{3/2}$} \\[2.5em] 
\includegraphics[width=0.10\textwidth]{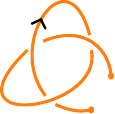} & \includegraphics[width=0.11\textwidth]{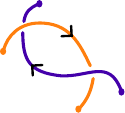} & \includegraphics[width=0.13\textwidth]{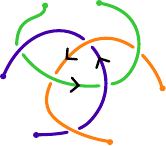} \\ \shortstack[c]{$v_2 = 1$\\$f_K(t) = -t^{-4}+t^{-3}+t^{-1}$} & \shortstack[c]{$lk = 1$\\$f_K(t) = -t^{1/2}-t^{5/2}$} & \shortstack[c]{$\hat{\mu} = -1$\\$f_K(t) = -t^{-3}+3t^{-2}-2t^{-1}+4-2t+3t^2-t^3$} \end{tabular} 
\caption{Topological measures of entanglement, namely the Jones polynomial ($f_K$), second Vassiliev invariant ($v_2$), linking number ($lk$) and Milnor triple linking invariant ($\hat{\mu}$), for different linkoids (diagrams of open curves).} 
\label{tab:linkoids_inv} 
\end{table*}

In Section \ref{subsec:model}, we describe the polymer model under study. In Section \ref{Mes}, we introduce the topological measures used to quantify the entanglement complexity of open and closed polymer chains.

\subsection{Polymer Model}
\label{subsec:model}

The system studied in this paper consists of melts of multibead FENE linear chains of dimensionless number density 0.84, interacting via a repulsive Lennard-Jones potential by Molecular Dynamics simulations, obtained in \cite{Panagiotou2013b}. All samples were equilibrated at temperature $T=1$ using a time step $\Delta t=0.005$ within a velocity Verlet algorithm with temperature control. All samples were pre-equilibrated using a hybrid algorithm.

We analyze chain configurations in the fully equilibrated polymer melts spanning a wide range of molecular weights, with chain lengths ranging from $N=10$ to $N=300$. Specifically, the systems studied correspond to  \[ N \in \left\{ \begin{aligned} &10,20,50,60,70,80,90,100,\\ &120,140,150,160,180,200,300 \end{aligned} \right\}. \]. For each $N$, we consider $10$ time separated frames, where a \textit{frame} denotes a single snapshot of the entire melt configuration taken from the equilibrium simulation and containing 100 polymer chains (generating chains of the melt in PBC). 

\subsection{Topological Measures of entanglement of Linear Polymers}\label{Mes}

Polymer chains can be represented as polygonal curves embedded in 3-space. Tools from knot theory provide a natural framework for investigating and characterizing their entanglement. In the case of ring polymers, determining knotting is straightforward by employing classical knot invariants \cite{adams2004knot}. However, linear polymers do not form mathematical knots, therefore it is more difficult to measure their mathematical complexity using classical methods. To quantify topological entanglement in linear polymer we employ for the first time a collection of measures of entanglement that are well defined for linear polymers without the need to approximate them by a knot (or knotoid). Namely, we employ the Gauss linking integral, the second Vasiliev measure, the Milnor measure and the Jones polynomial of open curves in 3-space \cite{Gauss1877, Panagiotou2021a, Panagiotou2020a,Barkataki2022, windy}. These metrics have the advantage of quantifying entanglement complexity rather than classifying knotting or linking. The precise definitions of these metrics can be found in Section \ref{Mes} of the Supplementary Information. Table \ref{tab:linkoids_inv} presents the values of the topological metrics introduced above for a selection of linkoids arising from projections of open curves. To understand the topological origins of polymer entanglement and whether it is related to linear polymer material properties, we examine how the mathematical entanglement complexity of polymer conformations evolves with molecular weight and whether the onset of the entangled regime of polymers is accompanied by increasingly complex entanglement.

Polynomial invariants, such as the Jones polynomial, provide powerful tools for distinguishing and classifying knot types. Recently, the Jones polynomial was rigorously extended to account for entanglement in open curves in 3-space \cite{Panagiotou2020a, Barkataki2022}. For open curves, the Jones polynomial, we denote $f_K$, has real coefficients and is a continuous function of the curve coordinates.  As the endpoints of the curves tend to coincide, the Jones polynomial of a collection of open curves tends to the Jones polynomial of the corresponding closed link in 3-space. 
 The Jones polynomial of a collection of open curves can be thought as  a weighted average over the Jones polynomials of all \textit{linkoids/knotoids} (open arc \textit{diagrams}) accessible through projection and captures both their diversity and relative frequency.

Even though the Jones polynomial is very useful as a whole, we also use simpler real valued topological parameters that are more intuitive to understand even though they are weaker in distinguishing knots, such as the second Vassiliev measure, the Gauss linking integral and the Milnor measure.

The second Vassiliev measure, we denote $v_2$, is a measure that quantifies knotting complexity and provides a concise descriptor of self-entanglement in open curves \cite{Panagiotou2021a}
It captures a global pattern of crossings in a projection of a curve, averaged over all projections. 
For linear polymers, the second Vassiliev
measure is a real number that is a continuous function of the chain
coordinates in 3-space. As the endpoints of a curve tend to coincide, it tends to the value of the second Vassiliev invariant of the corresponding knot.


The pairwise linking between two polymer chains can be quantified using the Gauss linking integral, we denote $lk$, a topological measure that captures the degree to which the chains wind around one another in three-dimensional space. In each sampled configuration of the melt, we identify pairs of chains based on the proximity of their centers of mass and compute the corresponding linking numbers. This focuses the analysis on chain pairs most likely to be intertwining significantly. 


Pairwise linking numbers alone are insufficient to capture collective topological features involving three interacting curves. In addition to the Jones polynomial, the topological complexity of three-chain entanglements can be quantified using the Milnor triple-linking measure, we denote $\hat{\mu}$, which captures higher-order linking that cannot be detected through pairwise linking numbers alone \cite{polyak,windy}. In each sampled melt configuration, nearest-neighbour triplets of chains are identified and their corresponding values of $|\hat{\mu}|$ are computed.


\section{Results}\label{Res}

In this section, we present the topological characterization of linear polymers in a melt and their scalings with respect to molecular weight. In Section \ref{subsec:hierarchy}, we investigate how topological complexity evolves with molecular weight at the level of individual chains, pairs of chains, and triplets of chains, highlighting the onset and growth of entanglement.  In Section \ref{subsec:tightness}, we discuss how entangled motifs, in single chains and triplets of chains, get increasingly localized with molecular weight. In Section \ref{subsec:diversity}, we characterize the diversity of the topological landscape accessible to the linear polymer chains with respect to molecular weight.

\subsection{Hierarchical Entanglement in Linear Polymers}
\label{subsec:hierarchy}

We employ the topological measures introduced in Section \ref{Mes}  to quantify single chain, pairwise and triple-chain entanglement of the linear polymers in a melt in equilibrium conditions as a function of molecular weight and provide a comparative study of their scaling behaviours.

\begin{figure}[ht]
    \centering
    \includegraphics[width=1\linewidth]{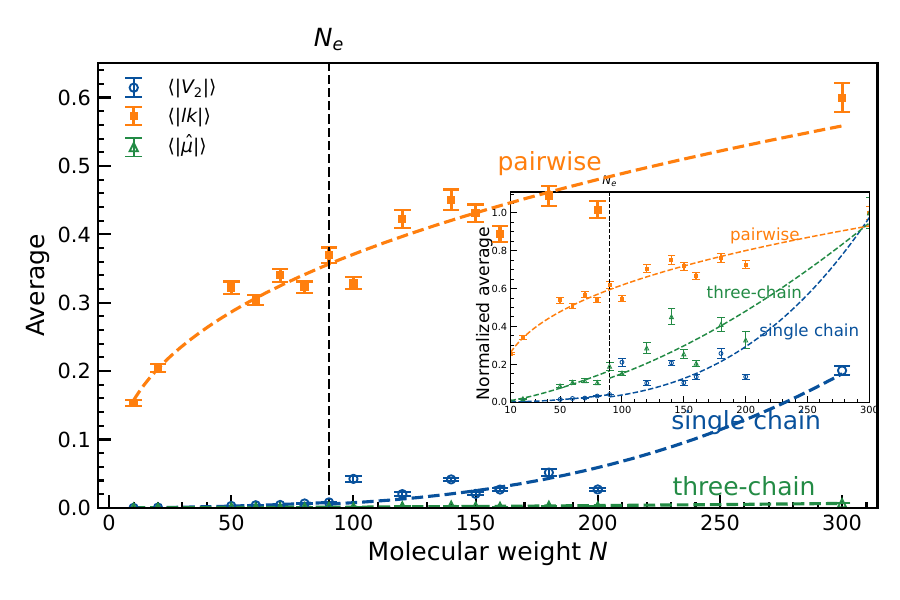}
    \caption{A comparison between measures of entanglement of single chain ($\langle|v_2|\rangle$), pair of chains ($\langle|lk|\rangle$), and triplet of chains ($\langle|\hat{\mu}|\rangle$) as a function of molecular weight $N$. Inset: A comparison between normalized (by maximum value) measures of entanglement of single, pair, triplet chain(s) as a function of molecular weight $N$.}
    \label{comparison}
\end{figure}


\begin{figure*}[ht] \centering \includegraphics[width=\textwidth]{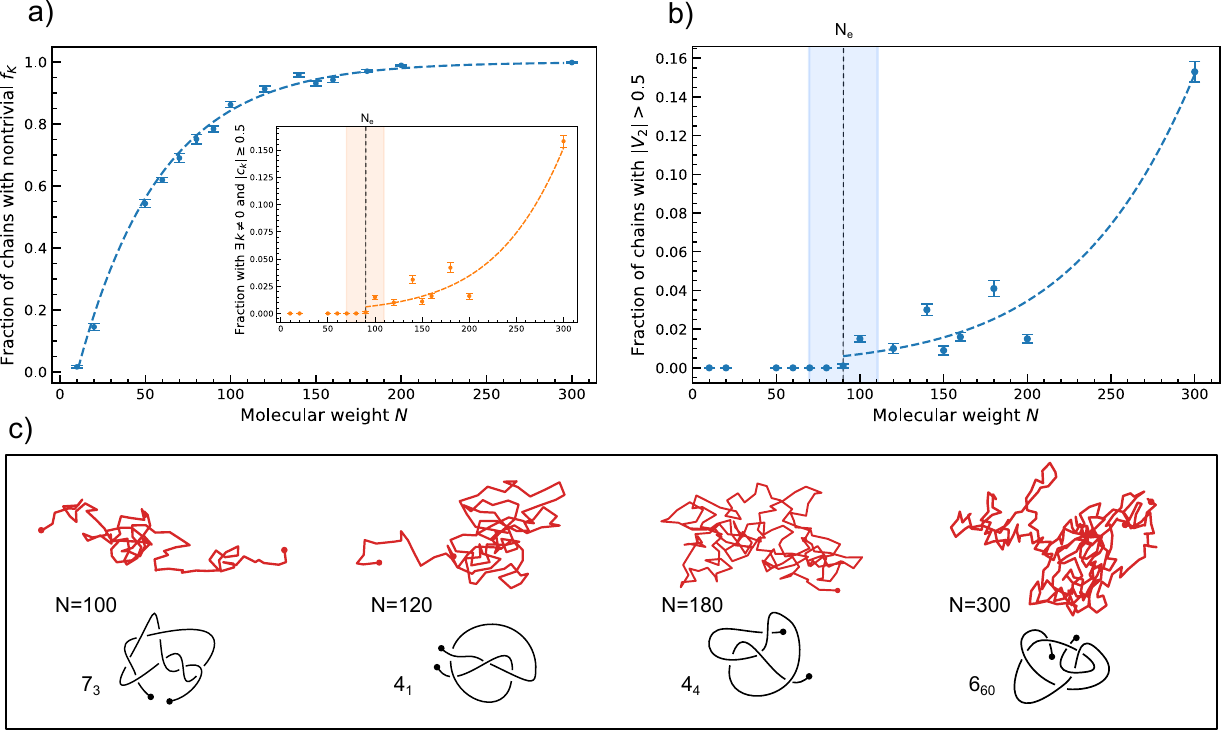}
\caption{ Topological complexity of linear polymer melts as a function of molecular weight $N$. (a) Fraction of chains with non-trivial Jones polynomial, $f_K$. We observe that non-trivial complexity grows with molecular weight, $N$, given by the function $\operatorname{P}_{nontriv}=1-1.21 \exp^{-N/N_0}$, with characteristic length-scale for non-triviality given by $N_0=49.39 \pm 0.52$. The inset shows the fraction of chains whose Jones polynomial contains at least one $t^k$, where $k\neq 0$ with $|c_k|\geq 0.5$, and where $c_k$ is the coefficient of $t^k$. The fit line corresponds to a logistic function, \(\operatorname{frac}(N)=\frac{1}{1+\exp\!\left[-(N-406.9)/62.1\right]}\) with midpoint, $406.9$ and scale parameter $62.1$. The fit yields $R^2=0.942$ ($N\geq 90$). (b) Fraction of chains with second Vassiliev invariant satisfying $|v_2|>0.5$. The shaded region highlights the crossover range $N\approx 90$ and it coincides with the entangled regime of polymers given by $N_e$. Non-triviality of the Jones polynomial become nearly universal (i.e. more than $80\%$ of the population) for $N\approx 90$ onwards and the second Vassiliev measure also becomes considerable beyond this molecular-weight. The fit line corresponds to the logistic function, $\operatorname{frac}(N)$, yielding $R^2=0.940$ ($N\geq 90$). (c) Representative polymer conformations, at $N=100$, $120$, $180$, and $300$, and the most dominant knotoid (diagram) respective to each chain. Among all sampled chains at a given $N$, the conformation shown is the one exhibiting the richest Jones-polynomial structure, namely the chain whose Jones polynomial contains the largest number of non-constant terms $t^k$ $(k\neq0)$ with coefficient magnitude $|c_k|\geq0.5$, where $c_k$ denotes the coefficient of $t^k$.}\label{fig:jones_v2_open} \end{figure*}

Figure \ref{comparison} shows the second Vassiliev measure, Gauss linking integral and Milnor measure as a function of molecular weight in a polymer melt of linear chains. All parameters increase with molecular weight indicating that single, pairwise and triple entanglement increase. In particular, we notice that all parameters have average values greater than zero and less than one at all molecular weights, indicating that, even at low molecular weight, topological complexity is emerging, while knots and links remain rare in the systems. Values of linking number close to 0.5 indicate that almost all pairwise interactions are entangled, while topological links may also be present. Values of the average second Vassiliev measure close to 0.2 indicate that all polymer chains attain self-entangled states from some perspective, while knots may be also present. The values of the Milnor measure indicate a weak presence of triple linking that is not captured by the linking number at these molecular weights. A comparison of the molecular weight scaling of the three topological observables corresponding to the three levels of organization, namely single chain, pairs and triplets reveals a clear hierarchy in the development of entanglement within the polymer melt.  


To better compare the scalings of the three parameters, we use a normalization by their maximum values which shows that the trends of increase for the three measures are comparable. The results are shown in the inset plot of Figure \ref{comparison}. Both the absolute Milnor measure, $\langle|\hat{\mu}|\rangle$, and the absolute second Vasilliev measure, $\langle|v_2|\rangle$, are fitted under piece-wise power law fit, which is split at $N_e\approx 90$, with fit functions $f(N)=aN^{b}$ for $N\leq 90$ and $N\geq 90$. For $\langle|v_2|\rangle$, the parameters are approximated as $a= 6.722\times 10^{-6}$, $b= 1.928$ for $N\leq 90$; and $a= 4.354\times 10^{-8}$, $b= 2.967$ for $N\geq 90$. The piecewise fit for $\langle|v_2|\rangle$ yields coefficient of determination $R^2\approx  0.918$. On the other hand, for $\langle|\hat{\mu}|\rangle$, the parameters are approximated as $a= 3.324\times 10^{-4}$, $b= 1.380$ for $N\leq 90$; and $a= 6.838\times 10^{-5}$, $b= 1.672$ for $N\geq 90$. The piecewise fit for $\langle|\hat{\mu}|\rangle$ yields coefficient of determination $R^2\approx 0.898$. In comparison, normalized $\langle|lk|\rangle$ can be globally fitted by square root function $f(N)=aN^b$ where $a= 1.112\times 10^{-1}$ and $b= 0.373$, yielding coefficient of determination $R^2\approx 0.934$.
The power-law fit functions show that the absolute second Vassiliev measure, $\langle|v_2|\rangle$ exhibits the most significant increase of exponents at the entanglment length $N_e$, followed by the Milnor measure, $\langle|\hat{\mu}|\rangle$, while the trend of increase for $lk$ remains unchanged for all $N$. These results suggest that global entanglement, captured by knotting and higher order linking is not fully captured by pairwise topological constraints and may be important for material properties.

\subsubsection{Entanglement Complexity of Single Chains}

The entanglement complexity of single chains can be captured by the second Vassiliev measure and by the Jones polynomial. While the second Vassiliev measure provides a real valued quantitative measure of knotting, the Jones polynomial can further classify the knot-type contributions to it.




Figure \ref{fig:jones_v2_open} (a) shows the fraction of chains exhibiting a non-trivial Jones polynomial as a function of molecular weight.  We observe that the fraction of chains exhibiting a non-trivial Jones polynomial increases sharply with molecular weight, reaching $50\%$ around $N \approx 50$, and continues to grow thereafter. More precisely, the growth of knotting is given by the function $\operatorname{P}_{nontriv}=1-1.21 \exp^{-N/N_0}$, with the characteristic length-scale for non-triviality given by $N_0=49.39 \pm 0.52$. This indicates the onset of a regime in which almost every chain exhibits a non-trivial topology (see Fig. \ref{fig:jones_v2_open} (a)). The characteristic length-scale for non-triviality is substantially smaller than the value reported for ideal random polygons ($N_0\approx 300$ Kuhn lengths, or about 450 steps \cite{deguchi1997universality, katritch2000tightness}), indicating a more rapid onset of non-trivial topology in systems of linear polymers. The latter is partially due to the fact that non-triviality for linear chains is different than for closed polygons, as they do not need to form topological knots to have a non-trivial Jones polynomial. To increase the threshold of non-triviality, we examine the fraction of chains with second Vassiliev measure, $|v_2|>0.5$, which captures open knots (see Fig. \ref{fig:jones_v2_open} (b)). We notice that the fraction of chains with second Vassiliev measure, $|v_2|>0.5$ is zero at low molecular weights and first becomes nonzero at $N\approx 90$. Interestingly, this crossover length coincides with the entanglement length, $N_e$, of this system \cite{Panagiotou2013b,Hoy2009}. The growth of the average fraction of chains with $|v_2|>0.5$ over all frames can be from $N\geq 90$ can be described by a logistic fit \(\operatorname{frac}(N)=\frac{1}{1+\exp\!\left[-(N-406.9)/62.1\right]}\) with midpoint, $406.9$ and scale parameter $62.1$. The fit yields $R^2\approx0.940$ ($N\geq 90$). This trend indicates the emergence of conformations with high topological complexity. Consistent with this observation, the inset of Fig. \ref{fig:jones_v2_open}(a) reveals a similar molecular-weight threshold for the emergence of Jones polynomials containing at least one non-constant term $t^k$ $(k\neq0)$ with coefficient $c_k$, such that, the magnitude $|c_k|\geq0.5$.  The growth of highly non-trivial topology from $N\geq 90$ can be described by the same a logistic fit,  $\operatorname{frac}(N)$ as above, yielding \(R^2=0.942\) (\(N\geq 90\)). Taken together, these results identify a characteristic length beyond which topological complexity evolves to increasingly complex entanglements that coincides with the entanglement length of polymers that signals a viscoelastic behavior transition. The topological transition associated with the viscoelastic properties of polymers is reflected also in the representative polymer conformations and their dominant knotoids shown in Fig. \ref{fig:jones_v2_open}(c), where increasingly complex knotted conformations emerge beyond the crossover and their growing topological complexity is quantified by the Jones polynomial. Table \ref{tab:knotoid-type} lists the dominant knotoid type for the conformations in Fig.~\ref{fig:jones_v2_open}(c) together with the percentage of projections in which it occurs.
\begin{table}[ht]
    \centering
    \begin{tabular}{c|c|c}
    $N$ & Dominant Knotoid & Percentage of Projections\\
    \hline
      $100$ & $7_3$ & $94$ \\
       $120$  & $4_1$ & $93.8$  \\
       $180$ & $4_4$ & $63.7$\\
       $300$ & $6_{60}$ & $60.2$\\
    \end{tabular}
    \caption{Percentage of occurrence of dominant knotoids in the polymer chains in Fig. 1(c)}
    \label{tab:knotoid-type}
\end{table}
The Jones polynomials of the dominant knotoids, namely $7_3, 4_1, 4_4$ and $6_{60}$, are given respectively as follows:

\noindent $f_{7_3}(t) = t^{-2}-t^{-3}+2t^{-4}-2t^{-5}+3t^{-6}-2t^{-7}+t^{-8}-t^{-9}$.\\
$f_{4_1}(t) = t^{2}-t+1-t^{-1}+t^{-2}$.\\
$f_{4_4}(t) = -t^{9/2}-t^4+t^{7/2}+2t^{3}-t^{2}+t$.\\
$f_{6_{60}}(t) = -t^{13/2}-t^6+t^{11/2}+2t^5-2t^{4}+2t^{3}-t^2+t$.

For comparison, the complete polymer conformations in  Fig. \ref{fig:jones_v2_open} (c) of varying molecular weight, namely $N=100, 120, 180, 300$, have Jones polynomials given respectively as follows:

\noindent $f_{100}(t) = 0.002t^{-1/2} +0.009t^{-1} +0.006t^{-3/2} +0.983t^{-2} +0.026t^{-5/2} -0.981t^{-3} -0.073t^{-7/2}+1.943t^{-4} +0.123t^{-9/2} -1.892t^{-5} -0.082t^{-11/2} +2.829t^{-6} +0.039t^{-13/2} -1.886t^{-7} -0.035t^{-15/2} +0.935t^{-8} -0.010t^{-17/2} -0.938t^{-9} +0.006t^{-19/2}-0.002t^{-10} -0.004t^{-21/2} +0.002t^{-23/2},$\\

$ f_{120}(t)= -0.002t^{-9/2} +0.001t^{-4} +0.006t^{-7/2} -0.005t^{-5/2} +0.955t^{-2} +0.005t^{-3/2} -0.950t^{-1} +0.024t^{-1/2} +0.991 -0.033t^{1/2} -0.976t +0.006t^{3/2} +0.968t^{2} -0.010t^{5/2} +0.010t^{3} +0.019t^{7/2} +0.001t^{4} -0.010t^{9/2},$\\

$ f_{180}(t)= 0.055t^{-1/2} +0.073 -0.002t^{-1} -0.028t^{-3/2} +0.849t -0.094t^{1/2} +0.127t^{3/2} -0.693t^{2} -0.027t^{5/2} +1.600t^{3} +0.615t^{7/2} -0.800t^{4} -0.577t^{9/2} +0.162t^{5} -0.078t^{11/2} -0.190t^{6} +0.012t^{13/2} +0.001t^{7} -0.005t^{15/2},$\\

$ f_{300}(t)= 0.00104t^{-1} -0.00417t^{-3/2} +0.00833t^{-1/2} +0.00521 -0.01146t^{1/2} +0.93333t +0.01146t^{3/2} -0.90104t^{2} +0.04375t^{5/2} +1.87604t^{3} -0.01354t^{7/2} -1.59479t^{4} +1.56771t^{5} +0.63542t^{11/2} -0.84167t^{6} -0.62396t^{13/2} -0.02708t^{7} -0.04688t^{15/2} -0.01875t^{8} +0.00104t^{17/2}.$

Note that the Jones polynomials computed for the complete polymer conformations contain real-valued coefficients which encode the full distribution of projected knotoid types rather than a single dominant topology. Nevertheless, for these particularly complex conformations, the coefficients of the leading monomials remain close to those of the corresponding dominant knotoids, indicating that the dominant projection class provides the principal contribution to the full Jones polynomial.


\subsubsection{Entanglement Complexity of Pairs of Chains}
\label{subsection_lk}
\begin{figure}[ht] \centering 
\includegraphics[width=\linewidth]{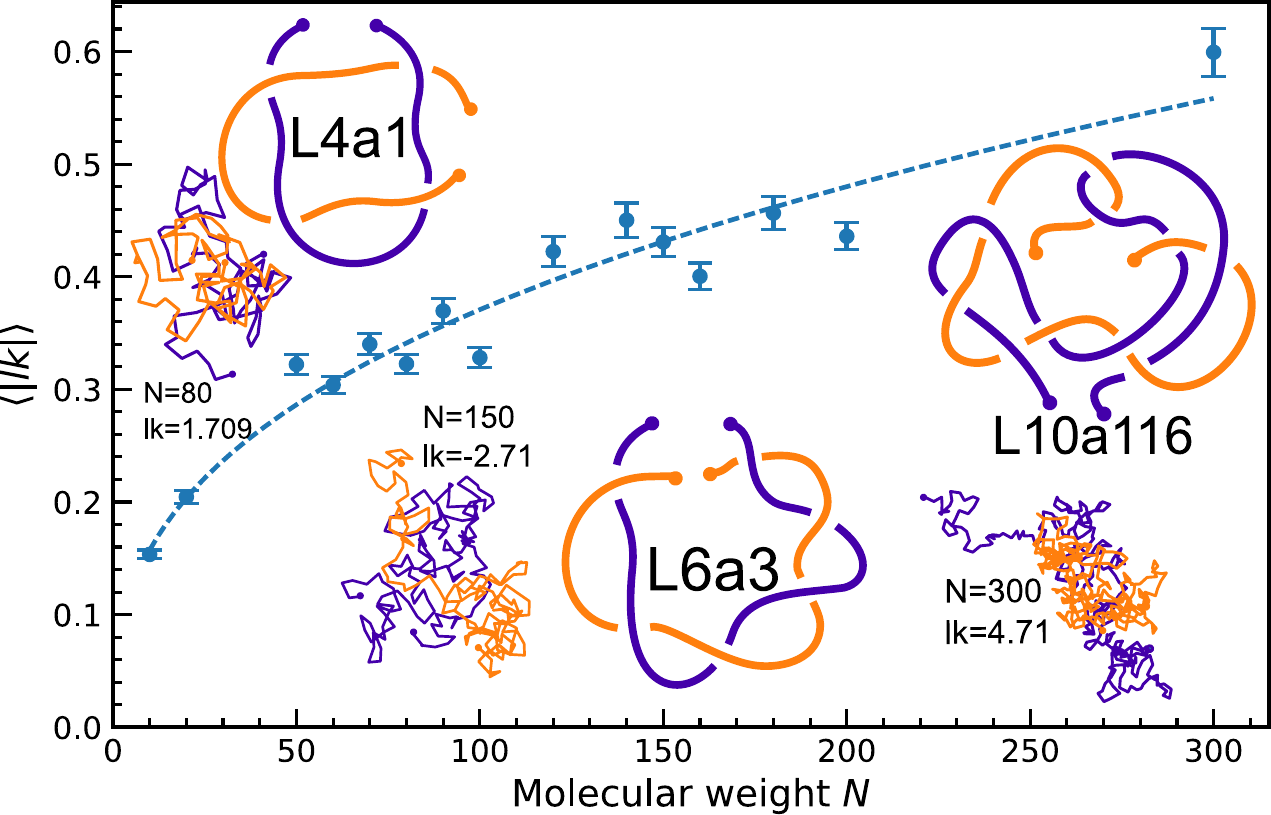}
\caption{Average absolute linking number as a function of molecular weight $N$. Representative link types with large linking numbers (lk $=2, 3$ and $5$, respectively) that occur frequently among chain pairs around $N=80$, $150$, and $300$ are shown, illustrating the growth of pairwise topological complexity with molecular weight. Pairs of polymer chains exhibiting some of the largest observed linking numbers (lk) at  $80$, $150$, and $300$ are also shown.} \label{fig:lkn_highlk} \end{figure}

The entanglement complexity of pairs of chains can be captured by the Gauss linking integral. Figure \ref{fig:lkn_highlk} shows that the average absolute linking number, $\langle |lk| \rangle$, increases steadily with molecular weight $N$, rising from approximately $0.15$ for $N=10$ to around $0.60$ for $N=300$. This trend indicates that longer chains exhibit a greater degree of mutual winding, leading to increasingly complex pairwise entanglements among neighboring polymer chains. The growth can be approximated by function $f(N)=aN^b$ where the parameters are approximated to be $a= 6.668\times 10^{-2}$ and $b=0.373$ with coefficient of determination $R^2\approx0.934$.
This result is between the $N^{1/2}$ scaling expected for random-walk process of length $N$ \cite{panagiotou2010linking} and reported scaling of giant polymer melts (chains of molecular weight, $N\approx 10^5$), approximately proportional to $N^{1/4}$ \cite{fornasa2026self}.

In Fig. \ref{fig:lkn_highlk}, we show three representative polymer pairs together with their dominant link-type linkoids. From the linking numbers alone, we can already infer a progression toward increasingly complex topological entanglements with increasing chain length. However, to identify the underlying dominant link-type linkoid, we evaluate the Jones polynomial of the polymer configurations. We find that the dominant link-type linkoids are \(L4a1\) at \(N=80\), \(L6a3\) at \(N=150\), and \(L10a116\) at \(N=300\), in standard Hoste-Thistlethwaite notation. The Jones polynomials of the corresponding dominant linkoids are given as follows:

\noindent $f_{L4a1}(t) = -t^{-9/2}-t^{-5/2}+t^{-3/2}-t^{-1/2}$\\
$f_{L6a3}(t) = -t^{-17/2}+t^{-15/2}-t^{-13/2}+t^{-11/2}-t^{-9/2}-t^{-5/2},$ and \\ 
$f_{L10a116}(t) = -t^{-5/2} +2t^{-7/2} -5t^{-9/2} +7t^{-11/2} -9t^{-13/2} +10t^{-15/2} -9t^{-17/2} +7t^{-19/2} -5t^{-21/2} +2t^{-23/2} -t^{-25/2}.$ 




\subsubsection{Entanglement Complexity of Triplets of Chains}
\label{subsection_mu}

\begin{figure}[ht] \centering 
\includegraphics[width=\linewidth]{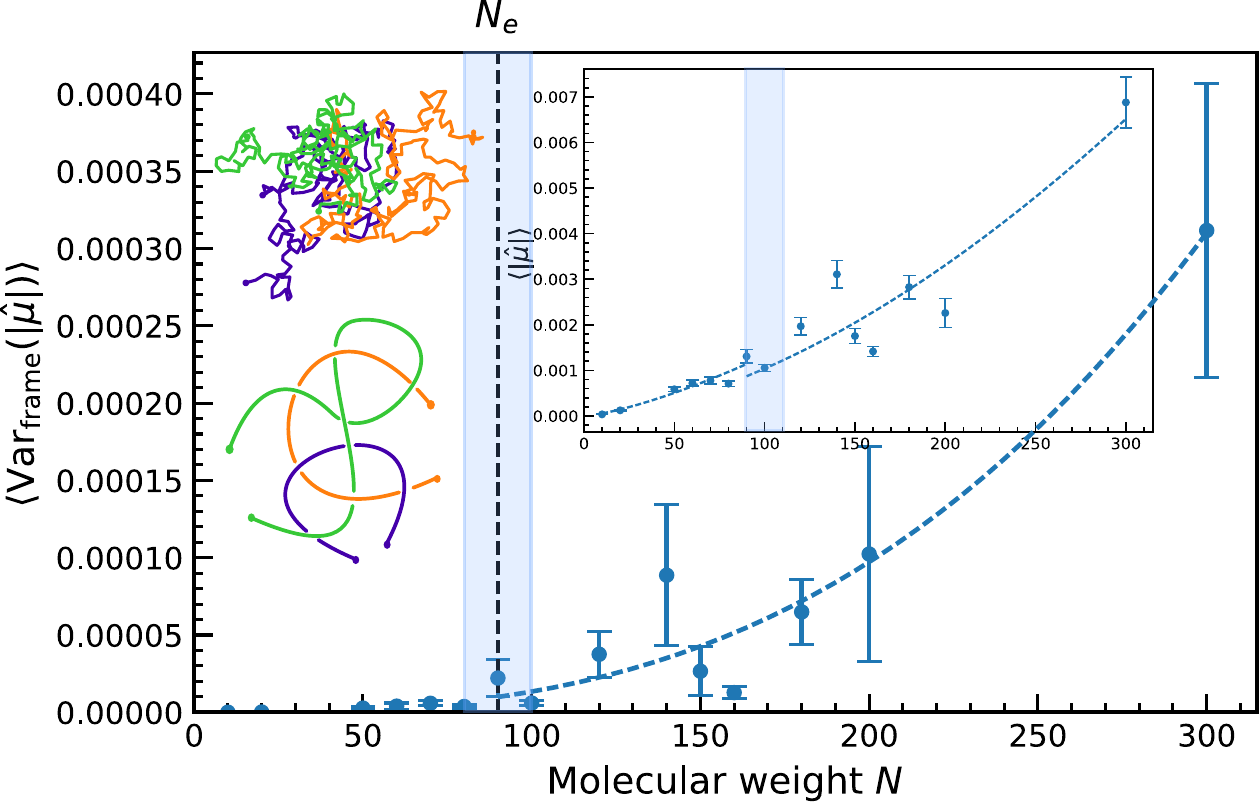}  
\caption{Frame-wise average variance of the absolute Milnor measure $\langle|\hat{\mu}|\rangle$ as a function of $N$. Inset (right): Average absolute Milnor measure as a function of $N$. Inset(left): A projection of a triplet of polymer chains with $N=200$ with $\hat{\mu}=-1$, indicating that the projected linkoid contains linking of Brunnian quality (linking of a triplet whose pairwise linking number is zero). The linkoid diagram having the same Jones polynomial as that of the polymer projection is also shown (More details on the example triplet are given in Section \ref{sec:more_milnor} of the Supplementary Information).} \label{fig:milnor} \end{figure}


Triple linking is of interest as it has been associated with material properties \cite{10.1021/acs.macromol.3c02054}. Overall, the values of the absolute Milnor measure $\langle|\hat{\mu}|\rangle$ are small but do show a high rate of increase. As triple linking of the type captured by the Milnor measure is a special type of entanglement, it is also interesting to explore its extreme values in a melt, which are highlighted by its variance. Figure \ref{fig:milnor} reports the frame-wise average variance of the absolute Milnor measure $\langle|\hat{\mu}|\rangle$ as a function of molecular weight, $N$. We notice that for $N\leq 90$ the variance  is negligible and almost constant, while it shows a sharp increase for $N\geq 90$. The latter indicates an increasing variety of triple linking that cannot be captured by the linking number alone in polymer melts as the molecular weight $N$ increases. The right inset of Fig. \ref{fig:milnor} shows that the average absolute Milnor measure, $\langle |\hat{\mu}| \rangle$, sustains small values, but increases with molecular weight $N$.  The trend of increase can be fitted by power law fit with functions $f(N)=aN^b$ where the parameters are approximated as $a= 2.286\times 10^{-6}$, $b= 1.380$ for $N\leq 90$ and $a= 4.703\times 10^{-7}$, $b= 1.672$ for $N\geq 90$ with coefficient of determination $R^2\approx 0.898$.

Unlike the Gauss linking integral, which quantifies entanglement between pairs of chains, the Milnor measure captures the collective topology of a chain triplet and can therefore detect higher-order links that are invisible to pairwise linking numbers, such as Brunnian links. 
An example is shown in the left inset of Fig. \ref{fig:milnor} which depicts a projection of three polymer chains of molecular weight $N=200$. This  projection of the triplet displays a Brunnian quality, namely the linkoid is non-trivial despite the pairwise linking numbers being $0$. In this projection, the Milnor triple-linking invariant is $\hat{\mu}=1$ and its Jones polynomial is 
\( V(t)=t^{-2}-t^{-1}+4-2t+3t^{2}-2t^{3}+2t^{4}-t^{5} \), further verifying its non-triviality.

We note that the average maximum absolute Milnor measure and the average probability of Brunninan kind linking also increase as well with molecular weight $N$. More details on the Brunnian analysis are provided in Section \ref{sec:more_milnor} of the Supplementary Information.

Taken together with the previous results, the increase in $\langle |\hat{\mu}| \rangle$ suggests the possible emergence of higher-order entanglements in which the topology of one chain is influenced by the collective arrangement of several surrounding chains.

\subsection{Localization and Tightness of Entanglement}
\label{subsec:tightness}

\begin{figure}[ht] \centering 
\includegraphics[width=\linewidth]{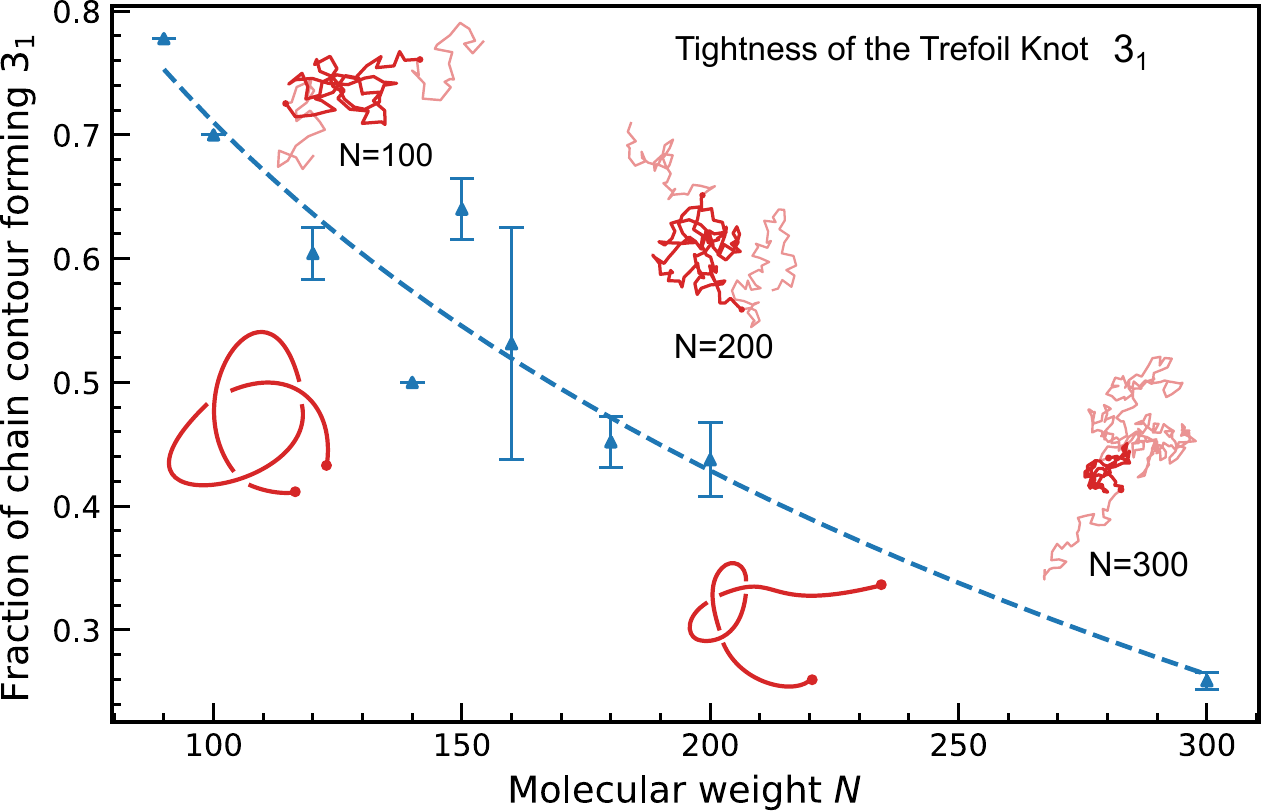} 
\caption{ Mean trefoil knot localization ratio $\langle r_N\rangle$ as a function of molecular weight $N$. Here, $r_N$ denotes the fraction of the polymer contour that ties the trefoil knot. The decrease of $\langle r_N\rangle$ with increasing $N$ indicates progressive localization of the trefoil, with an increasingly smaller portion of the chain required to sustain the same topological state. The solid line shows logarithmic fit of the form, \( r_N \approx -0.406 \ln N + 2.581 \), provides a good description of the data, with a coefficient of determination $R^2 = 0.914$.} \label{fig:knot_tight} \end{figure}

In Section \ref{subsec:hierarchy}, we showed that the onset of the entangled regime of polymers is the most pronounced as a crossover in the single chain and possibly the triple
chain levels, whereas pairwise linking exhibits a much more gradual response. In this section, we discuss how entangled motifs, in single chains and triplets of chains, get increasingly localized with molecular weight.

To investigate how the \textit{tightness} of a given knot type depends on $N$, we first identified highly knotted conformations from our polymer melt systems by selecting curves whose unknot frequency in the Jones polynomial spectrum was less than $5\%$. No such conformations were observed for chain lengths $N\leq 80$, while a nonzero population of candidate chains appeared for $N\geq 90$, suggesting that tightly knotted conformations only become accessible beyond the entanglement length $N_e$. This provides further evidence that knotting characteristics are related to the onset of the entangled regime in polymer melts. We found that the trefoil knot, $3_1$, was the most prevalent nontrivial knot type and persisted across the entire range studied i.e. $90\leq N\leq 300$. To quantify knot localization, each selected curve for a given $N$ was systematically shortened while tracking the persistence of the trefoil by evaluating the Jones polynomials of the intermediate subchains. The smallest continuous arc that had a dominant presence of the trefoil in its Jones polynomial was identified as the knotted region. Denoting by $N_\kappa$ the number of edges involved in the knotted region, we define the relative knot size as $r_N=\frac{N_\kappa}{N}$ which represents the fraction of the polymer contour involved in the formation of the trefoil. Figure \ref{fig:knot_tight} shows a monotonic decrease of $r_N$ with increasing $N$, indicating that although the dominant knot type remains unchanged, the fraction of the total chain required to sustain the trefoil knot becomes progressively smaller. A logarithmic fit of the form, \( r_N \approx -0.406 \ln N + 2.581 \), provides a good description of the data, with a coefficient of determination $R^2 = 0.914$. In other words, the knot becomes increasingly tight relative to the size of the polymer. Interestingly, the characteristic contour length required to sustain a trefoil is on the average $N_\kappa \approx 80$, which is similar to the entanglement length (see Fig. \ref{fig:knot_tight_tref_length} in Section \ref{sec:app_knot_tight} of the Supplementary Information) over the entire investigated range of molecular weights. This value is comparable to the most probable trefoil length reported for giant polymer melts, where localized trefoil components were found to be concentrated within contour segments of approximately $100$ monomers \cite{fornasa2026self}. 

The fact that tight knotting emerges at the entanglement length implies that such tight configurations may influence polymer dynamics by creating compact, long-lived self-entangled regions, possibly contributing to the glassy behavior of polymers. Indeed, these localized knots can act as compact topological obstacles that trap self-entanglements and restrict the motion of nearby chain segments. By concentrating a large fraction of the chain's contour length into a small region, they effectively increase the local chain thickness, potentially impeding reptation through the surrounding entanglement tube. As a result, increasingly localized knots may create inhomogeneity in the entanglement of the polymer and contribute to slower relaxation dynamics in high-molecular-weight polymers \cite{micheletti2011polymers, michieletto2016topologically, tubiana2011probing,Grosberg1988}.

\begin{figure}[ht]\centering
\includegraphics[width=1\linewidth]{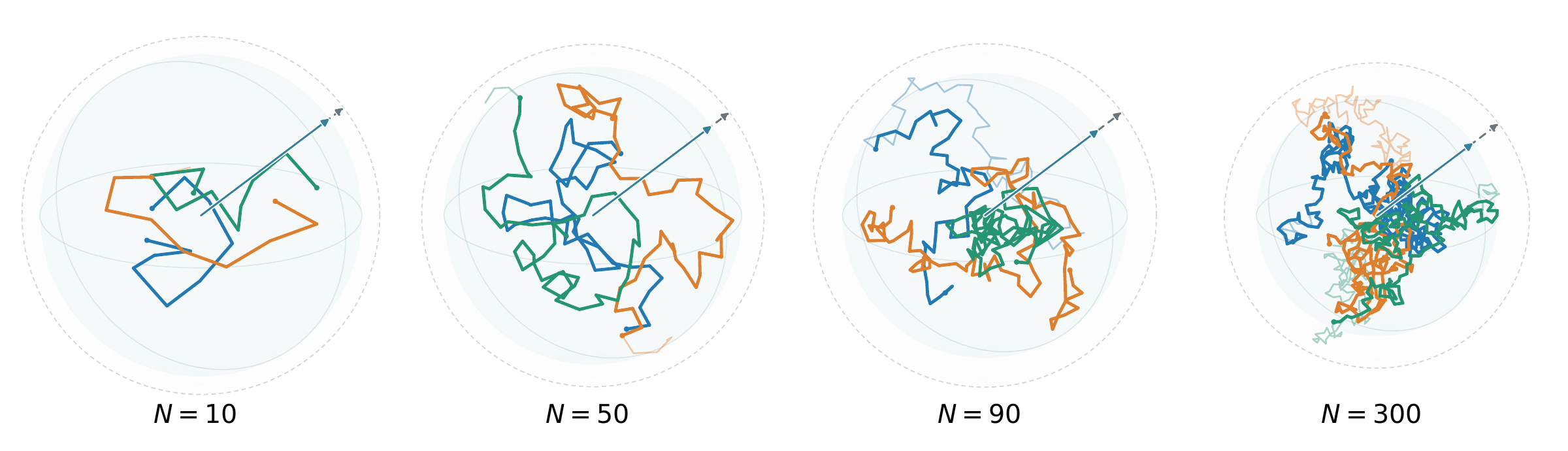}

\includegraphics[width=\linewidth]{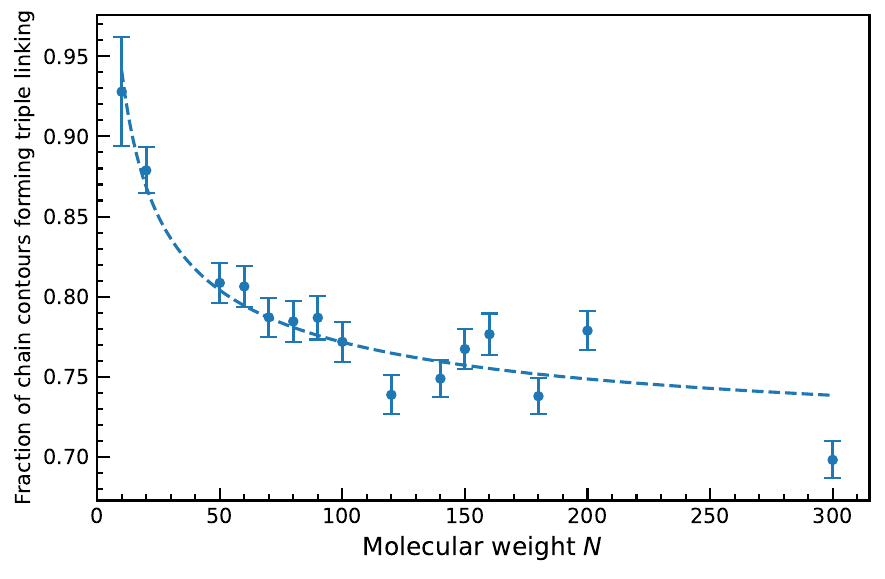}
\caption{Top: an illustration of the spheres where the triplets of partial chains contained in the sphere obtaining $|\hat{\mu}|$ at least $0.75\times|\hat{\mu}|$ of the full chains. Bottom: Average normalized radius of spheres $\frac{R_t}{\sqrt{N}}$ where $|\hat{\mu}|$ of triplets of partial chains contained in the sphere reaches $t\%$ threshold of the $|\hat{\mu}|$ of the pairs of complete chains as a function of $N$ for $t=75$. }   
\label{fig:tightness_mu} 
\end{figure}

To further explore the effects of knot tightening on the entanglement of the polymeric system, we investigate whether the localized trefoil knots (that are the most common tight knots in our systems) trap entanglements with surrounding chains. We do this by examining the linking between the trefoil-forming sub-chains and the other chains in the system. Our results showed that $\approx 22.22\%$ of the tight trefoil regions do trap entanglement with another chain(s), that is reflected in linking values greater than or equal to $0.9$ (see Fig. \ref{fig: trefoil_lk} of in Section \ref{sec:app_knot_tight} of the Supplementary Information for examples). 

We observe a weaker but similar trend of localization of entanglement, with respect to molecular weight in triplets of linear polymer chains. To detect tightness of triple linking,  for each triplet of chains, first we consider a sphere centered at the center of mass of the selected triplet of chains that encloses the entire triplet. We then define the normalized radius, $\frac{R_t}{\sqrt{N}}$, where $R_t$ is the radius of the sphere within which the  Milnor triple-linking measure of the sub-chain triplet (enclosed by the sphere of radius $R_t$) reaches $t\%$ of the Milnor triple-linking measure, $|\hat{\mu}|$, of the original full triplet. In Figure \ref{fig:tightness_mu}, we observe $\frac{R_t}{\sqrt{N}}$ as a function of chain length $N$, for $t=75$. We show that the average normalized radius of triplets, $\frac{R_t}{\sqrt{N}}$, decreases as $N$ increases to 300, providing evidence for localization of triple-linking patterns in melts of linear polymers. The observed decrease follows a $\mathcal{O}(N^{-1/2})$ scaling and is well described by $f(N)=aN^{-1/2}+b$,  with best-fit parameters \(a \approx 0.784\) and \(b \approx 0.693\). The fit yields a coefficient of determination of \(R^2 \approx 0.894\).

These results suggest that entanglement localization may also be emerging at higher order as the molecular weight of the chains increases.

\subsection{Diversity of the Topological Landscape of Linear Polymers}
\label{subsec:diversity}

\begin{figure*}[ht]\centering
\includegraphics[width=\linewidth]{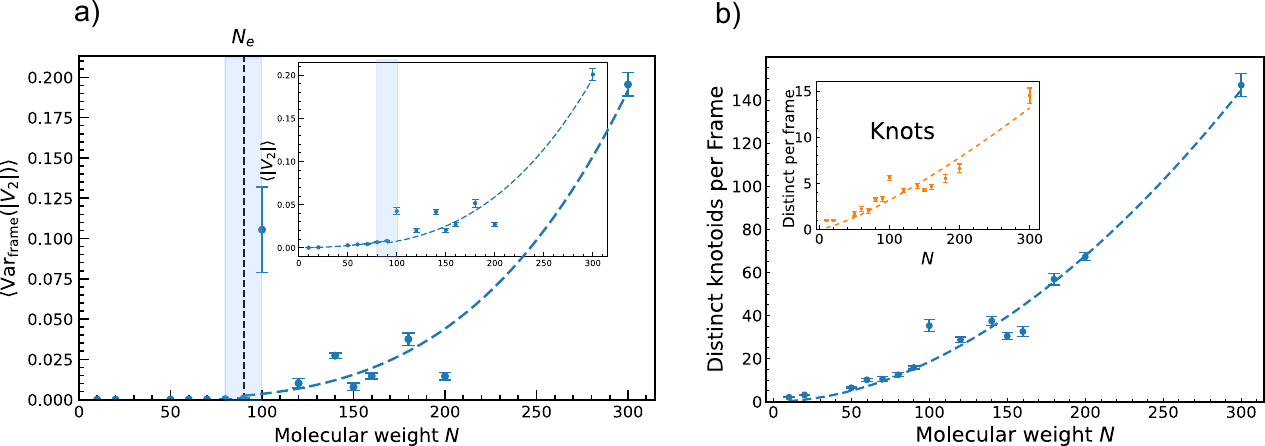}
\caption{ Topological diversity and complexity of polymer melts as functions of molecular weight $N$.  (a) Variance and Mean of the second Vassiliev measure. The simultaneous increase of the variance and mean of $|v_2|$ and knotoid diversity shows that the newly accessible topological states are increasingly complex. (b) Number of distinct knotoid Jones polynomials sampled by a chainsin a frame. The increase of this quantity indicates that longer chains explore a progressively larger topological state space and exhibit greater topological heterogeneity. The inset shows to growth in the number of knot-type knotoids with $N$.}\label{fig:topo_diversity_v2}
\end{figure*}

\begin{figure*}[ht] \centering 
\includegraphics[width=\textwidth]{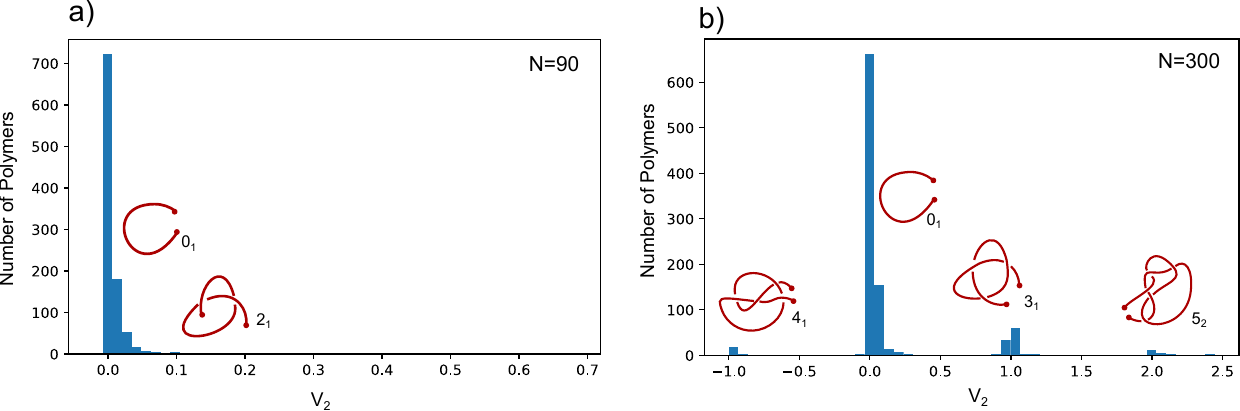}
\caption{ The distribution of the second Vassiliev measure, $v_2$, for  (a) $N=90$ and  (b) $N=300$. The results show that non-trivial topologies start becoming significant around $N=90$ and by $N=300$, distinct knot-types are observed in the ensemble.}\label{fig:topo_diversity_knotoids}
\end{figure*}

\begin{figure*}[ht] \centering 
\includegraphics[width=\textwidth]{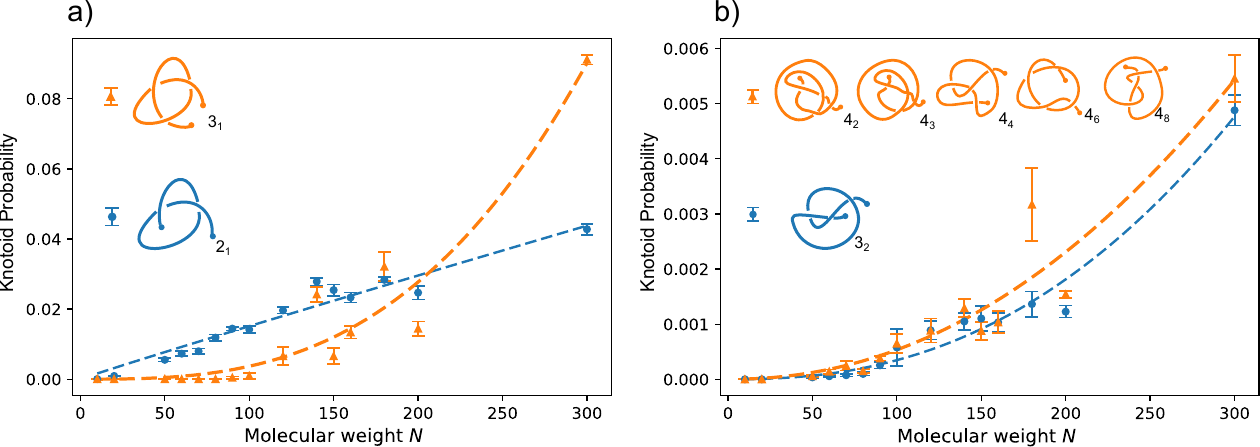}
\caption{Probability of occurrence of the most prevalent knotoid Jones polynomial classes (up to 4 crossings) as a function of molecular weight, $N$. Representative knotoid diagrams are shown as insets. The complexity of knotoid classes is shown to increase with $N$.}\label{fig:knotoids_emergence}
\end{figure*}

While Fig. \ref{fig:jones_v2_open} establishes the onset of non-trivial topology and the crossover to the entangled regime, it does not quantify the richness of the full topological state space accessible by the polymer melt system. To address this, we study the variance of the second Vassiliev measure, $v_2$, across polymer ensembles of varying molecular weight, $N$, as it captures both the spread of topological complexity and the occurrence of rare, strongly entangled conformations. The observed increase in the variance as well as the mean (shown in inset) of $|v_2|$ in Fig. \ref{fig:topo_diversity_v2}  (a) is a consequence of the growing population of topologically complex and strongly self-entangled (knotted) chains at larger molecular weights. In particular, the distributions of $v_2$ shown in Fig. \ref{fig:topo_diversity_knotoids} (a) and (b) reveal that, for $N\lesssim90$, the distributions are sharply peaked near $v_2=0$, indicating that most chains remain only weakly entangled despite the growth of non-trivial topology. Beyond $N\approx 90$, the distributions broaden and develop pronounced tails extending to larger $|v_2|$, reflecting the emergence of increasingly complex configurations. By $N=300$, distinct knot types are observed within the ensemble. In fact, the increase of topological complexity with $N$ can also be tracked in terms of the span of the Jones polynomial, which gives a lower bound on the crossing number, as shown in Fig. \ref{fig:span_stuff} of Section \ref{sec:single_chain} of the Supplementary Information.

Even though knots appear increasingly with molecular weight, most of the polymer chains are not knotted. However, even chains that are not obviously knotted attain entangled conformations that are topologically interesting from some perspectives, as it is reflective by the distribution of $v_2$. To analyze this, we examine the diversity of knotoids generated by polymer conformations under projection.   A \textit{knotoid} (or more generally a \textit{linkoid}) can be viewed as an open analogue of a knot (or link) diagram. A linear polymer can be viewed in terms of a weighted spectrum of topologically distinct knotoid diagrams under projection \cite{Panagiotou2020a, Barkataki2022,Millett2005,Sulkowska2012,goundaroulis2017topological,barbensi2025topologically}. The weight associated with a given knotoid is determined by the fraction of projection directions that produce it.  Across all molecular weights, we detect a total of $778$ distinct knotoid Jones polynomials, of which $41$ correspond to knot-type knotoids and $737$ are proper(pure) knotoids, i.e., knotoids that are not equivalent to any classical knot upon closure. Thus, over $94\%$ of the observed topological states are proper knotoids, revealing a substantially richer spectrum of polymer topologies than classical knot types alone. 


To quantify the diversity of accessible topologies, we consider the total number of distinct knotoid Jones polynomials sampled in a frame of the melt with $100$ polymer chains and observe its trend as $N$ varies. Fig. \ref{fig:topo_diversity_v2}  (b) shows that the frame-wise knotoid diversity increases with molecular weight, indicating that longer chains explore an increasingly richer topological state space. More precsiely, the number of distinct knotoid polynomials grows approximately as $ 3.285\times 10^{-3}\, N^{1.875},$ with coefficient of determination \(R^2 = 0.971\). For the subset corresponding to knot-type knotoids, the growth is described by $ 7.984\times 10^{-3}\, N^{1.299},$ with \(R^2 = 0.896\). This is consistent with the increase in the absolute average $v_2$ observed in the insert of Fig.  \ref{fig:topo_diversity_v2}  (a)
with an approximated trend with fit function $f(N)=aN^b$ for both $N\leq 90$ and $N\geq 90$. For $N\leq 90$, the coefficients are given by $a= 1.350\times 10^{-6}$ and $b= 1.928$, yielding coefficient of determination $R^2\approx 0.989$; for $N\geq 90$, the coefficients are given by $a= 8.743\times 10^{-9}$ and $b= 2.967$, yielding coefficient of determination $R^2\approx 0.895$. This indicates that increasing $N$ is accompanied by both the exploration of more complex topological states and increasing inter-chain heterogeneity in the topology ensemble in the melt with a given molecular weight $N$. The main plot of Figure \ref{fig:topo_diversity_v2}(a) shows an analysis of the variance of $|v_2|$, which is neglectable for $N\leq 90$, while for $N\geq 90$, the increase can be fitted by function $f(N)= 1.953\times 10^{-10}N^{3.630}$ with coefficient of determination $R^2\approx 0.648$, indicating the significant increase of diversity of knotting after the crossover at entanglement length $N_e$.
 Further details on the heterogeneity of the topological space, based on frame-level knotoid diversity metrics and Jones polynomial span analyses, are presented in Sections \ref{sec:hetero-more} and \ref{sec:span} of the Supplementary Information.

In general, for a polymer conformation, knotoids with larger crossing numbers emerge only at the highest molecular weights studied here. The knotoid classes shown in Figure \ref{fig:knotoids_emergence} are the ones that persist and exhibit significant probabilities over the full range of $N$ considered in this work. Interestingly, in Figure \ref{fig:knotoids_emergence} (a),  the probability of the $3_1$ knotoid eventually exceeds that of the simpler $2_1$ class, providing an early evidence that more complex topological motifs become increasingly favoured as the chain length grows. Both the classes follow power-law scalings, namely \( p(N)=0.015\left(\frac{N}{100}\right)^{0.9675} \) for the $2_1$ class with (\(R^2=0.943\)) and \( p(N)=0.00369\left(\frac{N}{100}\right)^{2.91} \) for the $3_1$ class  with (\(R^2=0.929\)). Fig. \ref{fig:knotoids_emergence}(b) displays knotoid classes of higher complexity than the $2_1$ and $3_1$ classes shown in panel (a). The $3_2$ knotoid and the various $4$ crossing classes become significantly populated only at larger molecular weights and remain comparatively rare. For the $3_2$ class, the best-fit relation was \( p(N)=3.47\times10^{-4}\left(\frac{N}{100}\right)^{2.38}, \) with \(R^2=0.968\). For the group representing $4$ crossing knotoids, the best-fit relation was \( p(N)=5.34\times10^{-4}\left(\frac{N}{100}\right)^{2.11}, \) with \(R^2=0.909\). This implies that increasingly complex knotoid classes, such as those with five or more crossings, become accessible and significant at even higher $N$. 

\section{Conclusion}
\label{Dis}

We employed novel topological measures to characterize the mathematical entanglement in melts of linear polymers at a single and collective level for the first time. The entanglement measures considered are evaluated directly on polymer configurations with no pre-processing. By combining the Jones polynomial, Vassiliev measure, Gauss linking integral, and Milnor triple-linking measure, we obtain a continuous description of topology spanning the single chain, pairwise, and three chain levels, showing that the onset of polymer entanglement is accompanied by coordinated growth with respect to molecular weight across these multiple levels of organization. Our results reveal that single and triple entanglement may be a contributing entanglement  factor characteristic of material properties.



Notably, we find that the probability of an individual polymer chain exhibiting non-trivial topology exceeds 50\% already at $N \approx 50$, approximately at the onset of topological constraints (as obtained from contour reducing algorithms). Single-chain global complexity measures, such as the Jones polynomial and the second Vassiliev measure, reveal a change of increase rate at a characteristic topological length scale at $N_e \approx 90$, in agreement with established estimates of the polymer entanglement length \cite{everaers2012topological,Panagiotou2013b,ubertini2023topological,Hoy2009}. 
A weaker, but similar crossover is observed for the Milnor triple-linking measure at the entanglement length as well, but not at the pairwise linking. This suggests that the emergence of entanglement effects in polymer melts cannot be fully understood in terms of pairwise constraints alone, but are instead accompanied by the development of topological organization across multiple levels of chain interactions. An interpretation of these results is that once a chain develops significant self-entanglement, it becomes increasingly effective at constraining neighboring chains, thereby promoting the rapid formation of an interconnected and highly entangled network. 

We also observe a trend toward increasing localization (tightness) of topological structure (knotting and less so, triple linking) with molecular weight. For chains containing tight trefoils, which is the most common knot motif, the relative knot size $r_N=N_\kappa/N$ decreases monotonically with $N$, while the contour length required to sustain a trefoil remains approximately constant, similar to the entanglement length ($N_\kappa \approx N_e$).  Similarly, for Milnor triple linking measure $\hat{\mu}$, the minimum fraction of the chain required to recover a fixed percentage of the total topological measure decreases systematically with molecular weight. Together, these results indicate that topological complexity becomes increasingly localized as chains grow longer, with nontrivial topology concentrated in progressively smaller portions of the polymer contour. The weak dependence of the characteristic topological length scale on $N$ suggests that knotting remains spatially confined even in longer chains in agreement with results for giant polymer chains ($N \approx 10^4$), where it is shown that connected sums of tight knots would become increasingly more likely \cite{fornasa2026self}. 


Finally, our knotoid diversity analysis on poylmer chains reveals that the topological state space explored by linear polymer chains in a melt is very broad. We find that more than 94\% of the observed topological states correspond to proper knotoids and that knotoid diversity, as determined by the Jones-polynomial, increases systematically with molecular weight. By tracking individual knotoid classes, we further reveal a hierarchical emergence of self-entanglement, with  complex knotoids (knotoids with higher crossing number) becoming significant only at progressively larger chain lengths. Remarkably, the onset of this topological diversity and complexity occurs near the established entanglement length, as evidenced by the second Vassiliev measure. The close correspondence between these measures (the second Vassiliev measure and the Jones polynomial) and the onset of the entangled regime suggests that knotoid statistics offer a sensitive topological descriptor of entanglement effects in polymer melts.

Together, these results establish open chain topological entanglement as a quantitative framework for investigating polymer entanglement and highlight the role of collective topological organization in entangled polymer systems. In particular, single and collective chain topology emerge as parameters reflecting the viscoelastic material properties of polymer melts of linear chains.  

\begin{acknowledgments}
K. B. was supported by the Leverhulme Trust  (Philip Leverhulme Prize 2024, P.I. Dr. Davide Michieletto) and Y.L, B. A. and E.P. were supported by NSF CAREER 2047587 (2246745), NSF FET-2505773 and NIH R01GM152735.
\end{acknowledgments}

\bibliographystyle{unsrt}
\bibliography{paper_database}

\newpage 

\appendix
\renewcommand{\appendixname}{}

\section*{Supplementary Information}

Supplementary Information on the topics discussed in the main text are provided here and they are organized into sections as follows:  Section \ref{Mes} provides formal mathematical definitions of the topological entanglement metrics used in this work. Section \ref{sec:single_chain} contains additional details and results associated with the single-chain topological analysis presented in the main text. Sections \ref{sec:lk} and \ref{sec:more_milnor} provide further details on the computation of the Gauss linking integral and Milnor measures, respectively.

\section{Topological Measures of entanglement of Open Curves}\label{Mes}

Since polymer chains can be represented as open/closed polygonal curves embedded in 3-space, tools from knot theory provide a natural framework for investigating and characterizing their entanglement.

A \textit{link} consists of one or more non-intersecting closed curves embedded in $\mathbb{R}^3$. A link with a single component is referred to as a \textit{knot}. To study their topology, knots and links are often represented by projecting them onto a plane. Such a projection is called a \textit{knot} or \textit{link diagram} where the overcrossing and undercrossing information is specified at each double-point, which we call \textit{crossing}. Different projections of the same closed knot/link yield topologically equivalent diagrams. More precisely, two diagrams represent the same knot or link if they can be related by a sequence of Reidemeister moves, which means that the corresponding embeddings in 3-space can be deformed to one another without cutting or gluing \cite{adams2004knot}. A knot/link diagram can be assigned an orientation by choosing a direction of traversal along each of the constituent components. A crossing is assigned a positive sign (resp. a negative sign) if the oriented overcrossing strand must be rotated counterclockwise by an angle less than $\pi$ (resp. clockwise) to align with the oriented undercrossing strand.

 A \textit{knotoid} (or more generally a \textit{linkoid}) can be viewed as an open analogue of a knot (or link) diagram. In addition to transverse double-points, a knotoid/linkoid diagram with $n$ components comes with $2n$ endpoints, and the two endpoints of every component, referred to as the \textit{foot} and \textit{head}, remain distinct from one another and from all crossings. Two diagrams are considered equivalent if they are related by isotopies and Reidemeister moves, provided that strands adjacent to endpoints do not move over or under another strand \cite{Turaev2012}. A \textit{trivial linkoid} is one which is equivalent to a linkoid with no crossings. A labelled linkoid with $n$ components is associated with a \textit{strand permutation}, $\sigma$, on its $2n$ endpoints, where $\sigma(i)$ pairs each endpoint $i$ with the endpoint belonging to the same component \cite{Barkataki2022}. 

 A collection of \textit{open curves} in 3-space can be viewed in terms of a weighted spectrum of topologically distinct knotoid/linkoid diagrams under projection \cite{Panagiotou2020a, Barkataki2022,Millett2005,Sulkowska2012,goundaroulis2017topological}. The weight associated with a given knotoid or linkoid is determined by the fraction of projection directions that produce it. For a given system of open curves, the knotoid/linkoid spectrum obtained from the ensemble of projections encodes both the diversity and relative frequency of topological structures associated to the system of open curves.

 The topological measures discussed in this section are computed directly on open curves in 3-space (with no pre-processing) and provide a single well-defined continuous real number value or polynomial with real coefficients for both open and closed curves in 3-space (for closed curves they reduce to integer topological invariants).

The second Vassiliev measure of a linear polymer chain and the Milnor measure of a triplet of polymer chains are computed by considering $500$, and $1000$ projection directions, respectively, uniformly distributed over $S^2$ \cite{Panagiotou2021a}. We evaluate the Jones polynomial, $f_K$, of a linear polymer chain over $1000$ projection directions uniformly distributed over $S^2$ by following the recently introduced parallel algorithm for the computation of the Jones polynomial \cite{barkataki2026parallel, ParallelJonesPolynomial2025}, which leverages the theory of linkoids \cite{Barkataki2022}. The Gauss linking integral was computed exactly (with no projection approximation) using the algorithm presented in \cite{Banchoff1976}.  The reported average values of all metrics are obtained by averaging these frame-wise means over $10$ independent polymer melt configurations.

\subsection{The Gauss linking integral of open and closed curves}

The Gauss linking integral is a topological measure that captures the degree to which two chains wind around one another in 3-space. 
More precisely, the linking number of two oriented open or closed curves in 3-space is given by a double integral over the two curves, namely,
\begin{definition} (Gauss Linking Integral \cite{Gauss1877})
The \textit{Gauss Linking Number} of two disjoint (closed or open) oriented curves  $l_1$ and $l_2$, whose parametrizations are $\gamma_1(t),\gamma_2(s)$ respectively, is defined as the following double integral over $l_1$ and $l_2$:

\begin{equation}\label{Gausslk}
L(l_1,l_2)=\frac{1}{4\pi}\int_{[0,1]}\int_{[0,1]}\frac{(\dot\gamma_1(t),\dot\gamma_2(s),\gamma_1(t)-\gamma_2(s))}{||\gamma_1(t)-\gamma_2(s)||^3}dt ds,
\end{equation}

\noindent where $(\dot\gamma_1(t),\dot\gamma_2(s),\gamma_1(t)-\gamma_2(s))$
is the \textit{scalar triple product} of $\dot\gamma_1(t),\dot\gamma_2(s)$ and
$\gamma_1(t)-\gamma_2(s)$.
\label{def:GLN}
\end{definition}

For closed curves, the Gauss linking integral is equal to half the algebraic sum of the signs of inter-crossings in the projection of the two curves in any projection direction. It is an integer and a topological invariant of the link. For open curves, the Gauss linking integral is equal to the average of half the algebraic sum of inter-crossings in the projection of the two curves over all possible projection directions. It is a real number and a continuous function of the curve coordinates. For both open and closed curves, it measures how many times one curve intertwines around the other.

\subsection{The Jones polynomial}

Polynomial invariants, such as the Jones polynomial, provide powerful tools for distinguishing and classifying knots and links.
It has been a challenge to associate it to open curves in 3-space that was treated only with approximation schemes. The Jones polynomial for both closed and open curves in 3-space was introduced only very recently \cite{Panagiotou2020a, Barkataki2022}. This definition not only coincides with the classical definition of the Jones polynomial in the case of closed curves \cite{Jones1985,Jones1987}, but also allows for the computation of the Jones polynomial of open chains with no closure imposed to the open chains. Open curves in 3-space can be associated to a weighted spectrum of knotoids/linkoids \cite{Panagiotou2020a,Barkataki2022,goundaroulis2017topological}, yet it was only in \cite{Panagiotou2020a,Barkataki2022} where the entire spectrum information is captured in one polynomial. The Jones polynomial of a linkoid is defined as follows :

\begin{definition}(\textit{Jones polynomial of a linkoid with respect to strand permutation} \cite{Barkataki2022, Barkataki2024_virtual})
The Jones polynomial of an oriented linkoid diagram, $L$, with respect to strand permutation, $\sigma$, is defined as, \begin{equation}f_{L} = (-A^3) ^{-\operatorname{Wr}(L)} \langle L \rangle \hspace{0.05cm},\end{equation}
where  $\operatorname{Wr}(L)$ is the writhe (the algebraic sum of signs of the crossings) of the linkoid diagram and $\langle L \rangle$ is the bracket polynomial of $L$, with respect to $\sigma$ which is characterized by the following skein relations and initial conditions:
\begin{equation}
\begin{split}
\left\langle\raisebox{-5pt}{\includegraphics[width=.05\linewidth]{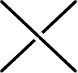}}\right\rangle=A\left\langle\raisebox{-5pt}{\includegraphics[width=.05\linewidth]{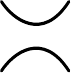}}\right\rangle +A^{-1}\left\langle\raisebox{-5pt}{\includegraphics[width=.05\linewidth]{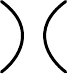}}\right\rangle,& \hspace{0.5cm}\bigl\langle \tilde{L}\cup \bigcirc\bigr\rangle=d\bigl\langle \tilde{L}\bigr\rangle, \hspace{0.5cm} \\\langle\bigcirc\bigr\rangle = 1,\quad  \left\langle S_\ell \right\rangle&=d^{|E/\langle \tau_S, \sigma \rangle|}.\hspace{0.5cm}
\label{bkt_sk_L}
\end{split}
\end{equation}
\noindent where $d=-A^2-A^{-2}$ ; $\tilde{L}$ is any linkoid diagram ; $S_\ell$ is the trivial linkoid formed by the collection of $n$ labelled open segments in a state, $S$, in the state sum expansion of $L$ and $\tau_S$ is the strand permutation of the linkoid, $S_\ell$. The term $|E/\langle \tau_S,\sigma\rangle|$ denotes the number of segment cycles in $S_\ell$ with respect to $\sigma$, where a segment cycle is an orbit of the action of the group $\langle \tau_S,\sigma\rangle$ on the set of endpoints $E$. The \textit{generalized bracket polynomial} of $L$, with respect to $\sigma$, can be expressed as the following state sum expression:
\begin{equation}
    \bigl\langle L \bigr\rangle \hspace{0.05cm} := \hspace{0.05cm} \sum_S A^{\alpha (S)} d^{|S| + |E/\langle \tau_S, \sigma \rangle| -1} \quad , 
\end{equation}
\noindent where $S$ is a state corresponding to a choice of smoothing over all double points in $L$;\hspace{0.05cm} $\alpha(S)$ is the algebraic sum of the smoothing labels of $S$ and $|S|$ is the number of circular components in $S$. 
\label{def_jones}
\end{definition}

The Jones polynomial of a collection of open curves is defined as follows :

\begin{definition} (The Jones Polynomial of a Collection of Open Curves \cite{Barkataki2022})
Let $l$ denote a collection of open curves in 3-space. Let $(l)_{\vec{\xi}}$ denote the linkoid corresponding to the projection of $l$ on a plane with normal vector $\vec{\xi}$. The normalized bracket polynomial of $l$, in variable $A$, is defined as: 
\begin{equation}\label{avnk}
f_{l}=\frac{1}{4\pi}\int_{\vec{\xi}\in S^2} f_{(l)_{\vec{\xi}}} dS
\end{equation}
\noindent where $f_{(l)_{\vec{\xi}}}$ is defined as in Definition \ref{def_jones} and the integral is over all vectors in $S^2$ except a set of measure zero (corresponding to irregular projections). 
The Jones polynomial of $l$ is the obtained by substituting $A=t^{-1/4}$.
    \label{def:jones_open}
\end{definition}

For closed curves, the Jones polynomial defined in Eq. \ref{avnk} is  a topological invariant and coincides with the classical Jones polynomial of a knot/link. For open curves, the Jones polynomial has real coefficients and is a continuous function of the curve coordinates.  As the endpoints of the curves tend to coincide, the Jones polynomial of a collection of open curves tends to the Jones polynomial of the corresponding closed link in 3-space. 

Since a given collection of open curves, $l$, gives rise to only finitely many distinct linkoid types under projection \cite{Panagiotou2020a, Barkataki2022}, its Jones polynomial may be written as \begin{equation}
    f_{l}(t)=\sum_i p_i\,f_{L_i}(t), 
\end{equation}where $f_{L_i}(t)$ is the Jones polynomial of the linkoid, $L_i$, and $p_i$ is the fraction of projection directions yielding that linkoid. Thus, the Jones polynomial of a collection of open curves represents a weighted average over the Jones polynomials of all linkoids accessible through projection and captures both their diversity and relative frequency.

\subsection{The second Vassiliev measure}

The second Vassiliev measure, $v_2$, quantifies knot-like complexity and provides a concise descriptor of entanglement in open curves. For an open curve in three-dimensional space, $v_2$ is defined as follows \cite{Panagiotou2021a}:

\begin{definition}\label{V2Geom} (Second Vassiliev Measure)
Let $l$ denote a curve in 3-space with parametrization $\gamma$. The second Vassiliev measure of $l$ can be expressed as:

\begin{equation}\label{sllg}
\begin{split}
    v_2(l) 
    &= 
      \frac{1}{8\pi} 
      \int_{\vec{\xi}\in S^2}
        \sum_{j_1>j_2>j_3>j_4\in I_{\vec{\xi}}^*}
        \epsilon(j_1,j_3)\epsilon(j_2,j_4)\,
      dA,
\end{split}
\end{equation}

\noindent 
where $\epsilon(s,t)=\pm1$, is the sign of the crossing between the
projection of $\gamma(s)$ and $\gamma(t)$, and where $I_{\vec{\xi}}^*$
denotes the set of 4-tuples of alternating crossings (i.e., crossings
such that if the projection of $\gamma(j_1)$ is over, resp.~under,
that of $\gamma(j_3)$, then the projection of $\gamma(j_2)$ is under,
resp.~over, that of $\gamma(j_4)$) in the projection to the plane with
normal vector $\vec{\xi}$.

\end{definition}

The second Vassiliev measure captures a global pattern of crossings in a projection of a curve, averaged over all projection directions. 
For closed curves, the second Vassiliev measure is an integer topological invariant of knots. For linear polymers, the second Vassiliev
measure is a real number that is a continuous function of the chain
coordinates in 3-space. As the endpoints of a curve tend to coincide, it tends to the value of the second Vassiliev invariant of the corresponding knot. Even though the second Vassiliev measure cannot distinguish as many knots and knotoids as the Jones polynomial, it is useful as it results in a single real value parameter indicative of knotting.

\subsection{Milnor measure of entanglement for triplets of open curves in 3-space}


Pairwise linking numbers alone may be insufficient to capture collective topological features involving three interacting curves (see for exammple the Borromean ring). A new measure of topological entanglement in triplets of open curves in 3-space based on the Milnor triple linking number of links is introduced in \cite{windy}. This measure is constructed based on the the triple linking number of linkoid diagrams which is defined below \cite{windy,milnor_isotopy,polyak}.

For a linkoid $L=L_1 \cup L_2 \cup L_3$, and for $i\neq j\neq k\in\{1,2,3\}$, the Gauss diagram notation $\langle\text{  }\arcircle{i}\rightarrow\arcircle{j}\text{  },\mathcal{D}\rangle$ denotes the sum of signs of all chords corresponding to crossings where $l_i$ is over $l_j$ in a chord diagram $\mathcal{D}$ for the linkoid diagram of $L$, the arrow in the diagram points from the component that is over to the component that is under. 
    
    For an oriented three component link with given starting points for each component, $\langle\text{  }\arcircle{i}\rightarrow\arcircle{j}\rightarrow\arcircle{k}\text{  },\mathcal{D}\rangle$ denote the sum of products $\sum_{A\in S}\sum_{B\in S_A^j}\epsilon(A)\epsilon(B)$ where $S$ is the set of all crossings on $L_j$ satisfying $L_i$ is over $L_j$; and $S_A^j$ is the set of all crossing on $L_j$ after the corresponding $A$ up to the orientation of $L_j$, with respect to the starting point on $L_j$, satisfying $L_j$ is over $L_k$.

    A sub-pattern of a three-component Gauss diagram is the Gauss diagram of the two types of crossings involved in such Gauss diagram, i.e. for Gauss diagram $\text{ }\circled{i}\rightarrow\arcircle{j}\rightarrow\arcircle{k}\text{ }$, the sub-patterns are $\text{ }\arcircle{i}\rightarrow\arcircle{j}\text{ }$ and $\text{ }\arcircle{j}\rightarrow\arcircle{k}\text{ }$.

    Using the three-component Gauss diagram notation, the triple linking number of a linkoid is defined as follows:

    \begin{definition}(Triple Linking Number of a Linkoid \cite{windy,milnor_isotopy,polyak})
        Let $L=L_1\cup L_2\cup L_3$ be a linkoid with 3 components, let $\mathcal{D}$ be the chord diagram of $L$ and $L^*$ be its mirror image. We define $\Bar{\mu}_{ijk}(L)$, where $i,j,k \in \{1,2,3\}$, as:
    \begin{equation}\begin{split}\Bar{\mu}_{ijk}(L)=&\langle\text{ }\arcircle{j}\rightarrow\arcircle{i}\rightarrow\arcircle{k}+\arcircle{i}\rightarrow\arcircle{k}\leftarrow\arcircle{j}\\
    &+\arcircle{k}\leftarrow\arcircle{j}\leftarrow\arcircle{i}\text{ },\mathcal{D}\rangle\mod \alpha_{ijk}(L)\end{split}\end{equation}
    where $\alpha_{ijk}(L)$ is the greatest common divisor of the the four ordered linking numbers $lk_{ij},lk_{ik},lk_{jk},lk_{ji}$, in which $lk_{ij}$ denotes the sum of signs of all crossings where $L_i$ is over $L_j$. The triple linking number of the linkoid $L$ is defined as:
    \begin{equation}\hat{\mu}(L)=\frac{1}{6}\sum_{(i,j,k)\in A}(\Bar{\mu}_{ijk}(L)+\Bar{\mu}_{ijk}(L^*))\label{eq:mu-linkoid}\end{equation} where $A=\{(1,2,3),(2, 3, 1), (3,1,2)\}$.
    \end{definition}

Using the triple linking number of linkoids as in Eq. \ref{eq:mu-linkoid} , the Milnor measure for a triplet of open curves in 3-space is defined as:
\begin{definition} (Milnor Measure for a triplet of Open Curves) Let $L$ be a triplet of open curves in 3-space. The Milnor measure of $L$ is defined as,
\begin{equation}\hat{\mu}(L)=\frac{1}{4\pi}\int_{\xi\in S^2}\hat{\mu}((L)_\xi) dS \label{eq:milnor_open}\end{equation} 
where $(L)_\xi$ is the projected linkoid diagram of $L$ onto a plane with normal vector $\xi$, the measure is an average over all possible projection directions $\xi\in S^2$.
\end{definition}

For triplets of closed curves in 3-space, the Milnor measure obtains integer values which coincides with the triple linking number of any projected link diagram $L_\xi$ of $L$. For triplets of open cures in 3-space, the Milnor measure obtains real values and is a continuous function of the curves' coordinates. 

In \cite{windy} it is shown that the triple linking number and measure can capture linking of triplets that is not captured by the linking number, either because the linking number is zero or because the pairwise linking of any two components does not involve the third one (is separated).

\section{More on the Topological Complexity of Single Chains}
\label{sec:single_chain}

This section presents observations on the topological complexity of single chains. More precisely, we discuss the span of the Jones polynomial of the polymer chains; discuss the heterogeneity of the single chain topological space and remark on the length of tight trefoils tied by linear polymer chains.

\subsection{The Span of the Jones Polynomial and Crossing Number}
\label{sec:span}
\noindent The Span of the Jones polynomial is defined as follows:
\begin{definition}
    (Span of the Jones Polynomial) Let $L$ be a link in $\mathbb{R}^3$ and $f_L(t)$ denote its Jones polynomial. The span of $f_L(t)$ is defined as, $$\operatorname{span} f_L(t) = d_{max}f_L(t) - d_{min}f_L(t)$$ where, $d_{max}f_L(t)$ and $d_{min}f_L(t)$ denote the maximal and minimal degrees of $f_L(t)$, respectively.
\end{definition}




\begin{figure}[ht] \centering 
\includegraphics[width=\linewidth]{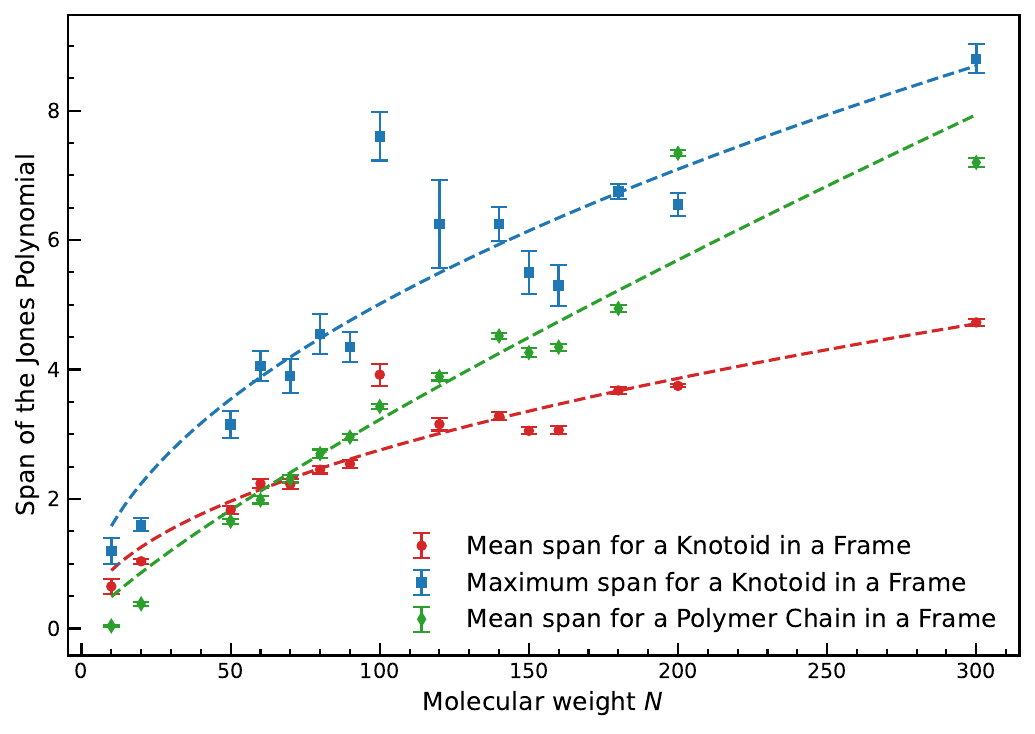}
\caption{The Jones-polynomial span (which gives a lower-bound on the crossing number) as a function of molecular weight $N$. Shown are the mean span of distinct knotoids in a frame of the melt (red), the maximum span in a frame of the melt (blue), and the span of the Jones per polymer chain in a melt(green). All measures increase with $N$, indicating the emergence of increasingly complex topology (crossing number) in longer polymers.}\label{fig:span_stuff}
\end{figure}
The span of the Jones polynomial gives a lower bound on the crossing number of a link, a difficult to computee topological invariant \cite{murasugi1987jones}. We use the span of the Jones polynomial to quantify entanglement complexity with varying molecular weight. As shown in Fig.\ref{fig:span_stuff}, all 3 span-based measures increase with molecular weight $N$, indicating that the growth in knotoid diversity is accompanied by increasing topological complexity. The mean span of distinct knotoids in a frame (red) rises steadily with $N$ as $0.29\times N^{0.487}$ with $R^2$-score $0.892$, while the maximum span within a frame (blue) reveals that increasingly complex knotoids (high crossing numbers) become accessible as the polymers get longer and it rises as $0.499\times N^{0.501}$ with $R^2$-score $0.837$. The span of the average Jones polynomial i.e. the total Jones polynomial of a chain in  a frame (green) also reflects this growing trend as $0.074\times N^{0.819}$ with $R^2$-score $0.933$.

\subsection{Heterogeneity of the Topological Space of Single Polymer Chains}
\label{sec:hetero-more}

\begin{figure}[ht] \centering 
\includegraphics[width=\linewidth]{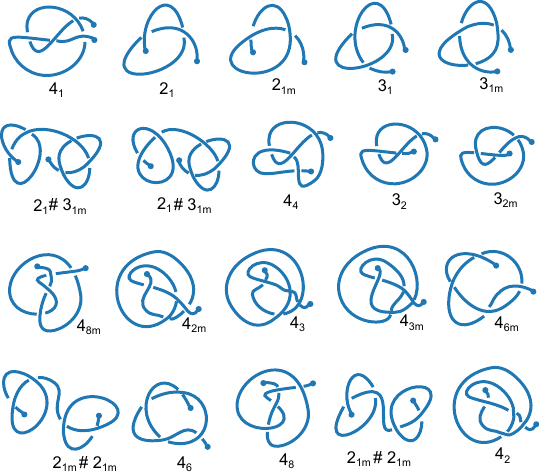}
\caption{Table of the 20 most dominant knotoids in the linear polymer melt systems in study (over all $N$).}\label{fig:knotoid_emg}
\end{figure}

To quantify the topological diversity accessible to the polymer melt system, we analyzed the knotoids generated by polymer conformations across all molecular weights and we identified a total of $778$ distinct knotoid Jones polynomials. Figure \ref{fig:knotoid_emg} shows the 20 most prevalent knotoid types present in the linear polymer melts. In Fig. 9 of the main paper, we show the probability distributions of a subset of the dominant knotoids.

\begin{figure}[ht] \centering 
\includegraphics[width=\linewidth]{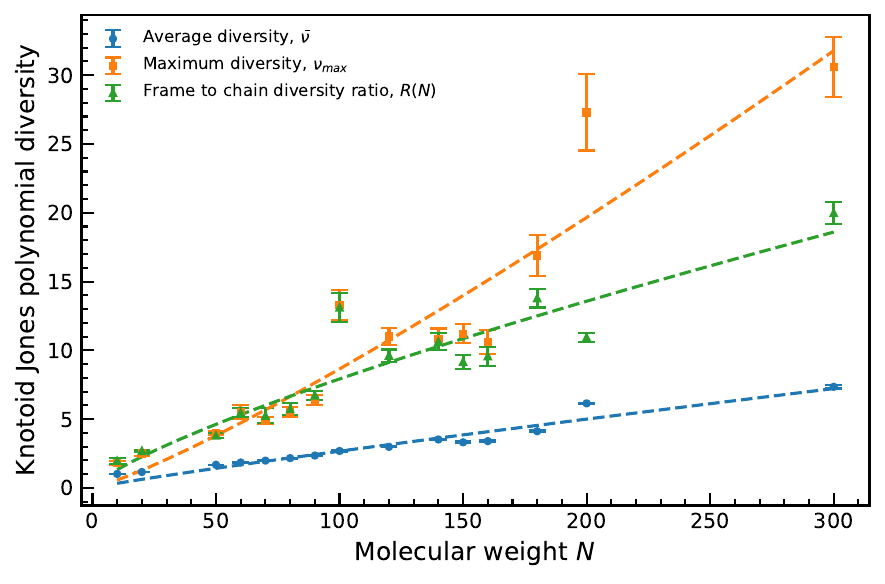}
\caption{ Topological diversity and complexity of polymer melts as functions of molecular weight $N$: Average number of distinct knotoid Jones polynomials sampled by a chain, $\bar{\nu}$, maximum number sampled by any chain within a frame, $\nu_{\max}$, and the frame-to-chain diversity ratio, $R(N)=\nu_{\mathrm{frame}}/\bar{\nu}$. The increase of all three quantities indicates that longer chains explore a progressively larger topological state space and exhibit greater topological heterogeneity.}\label{fig:topo_diversity_knotoids_3meas}
\end{figure}

\begin{figure}[ht] \centering 
\includegraphics[width=\linewidth]{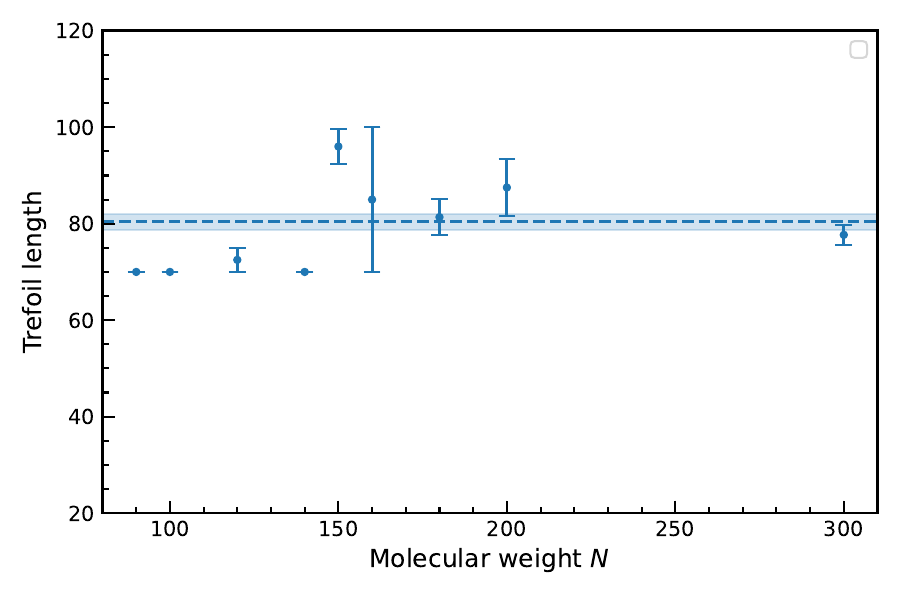}
\caption{ The average contour length of a chain required to sustain a tight trefoil knot as a function of $N$.} \label{fig:knot_tight_tref_length} \end{figure}

\begin{figure}[ht]
    \centering
    \includegraphics[width=\linewidth]{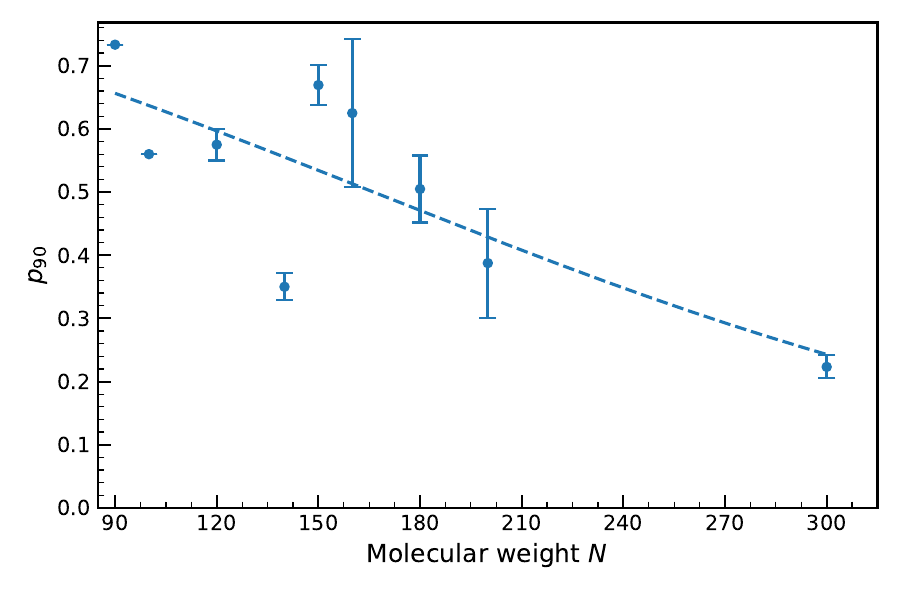}
    \caption{Average minimum ratio between the length of sub-chain and the length of the full chain for sub-chains with $|v_2|$ reaching the $90\%$ thresholds for $|v_2|$ of the full chain as a function of $N$}
    \label{fig:v2_tightness_sp}
\end{figure}

\begin{figure}[ht]
    \centering
    \includegraphics[width=\linewidth]{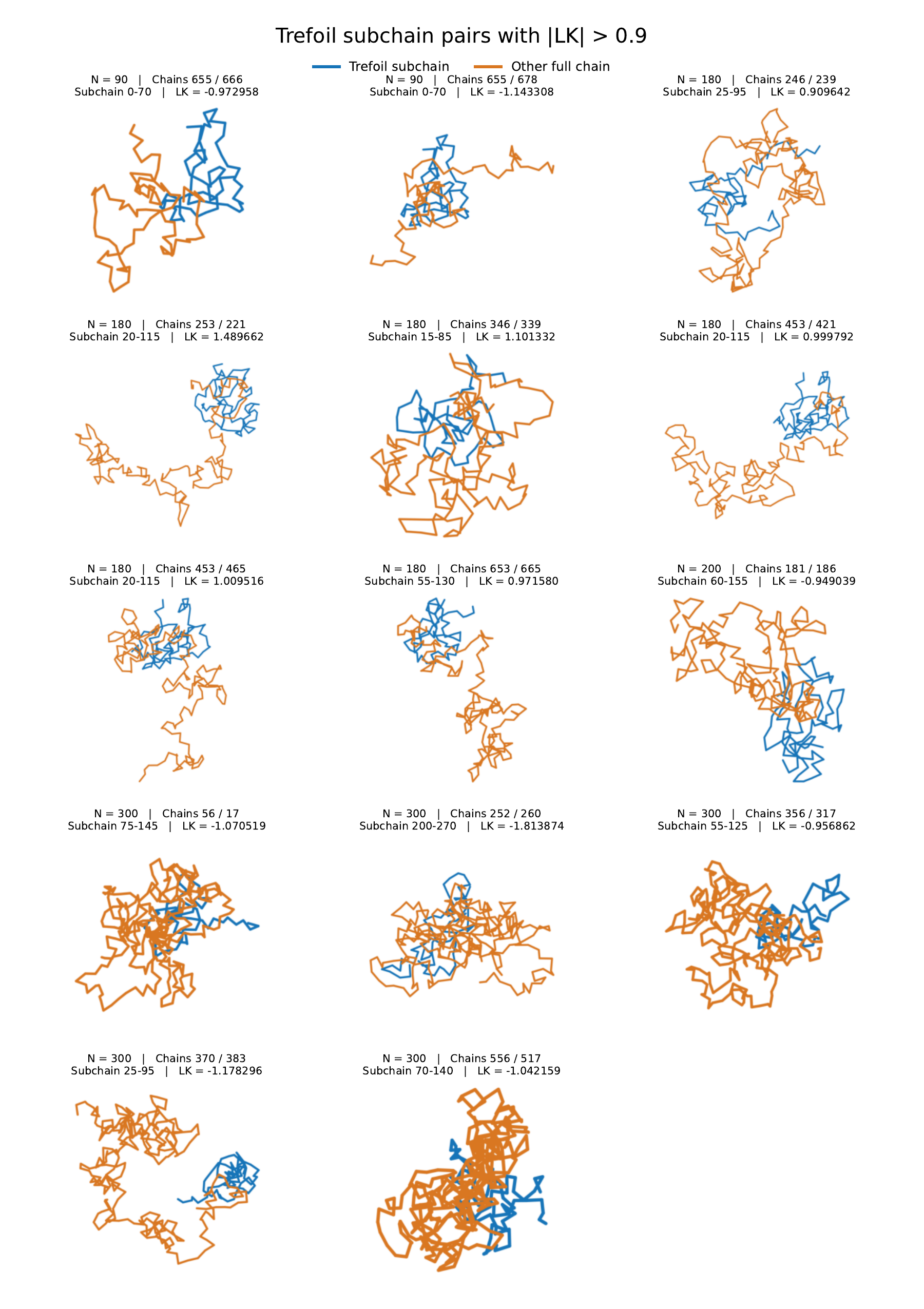}
    \caption{Entanglements of trefoil-forming sub-chains and chains in the same frame with high $lk$}
    \label{fig: trefoil_lk}
\end{figure}

\begin{figure}[ht]
    \centering
    \includegraphics[width=\linewidth]{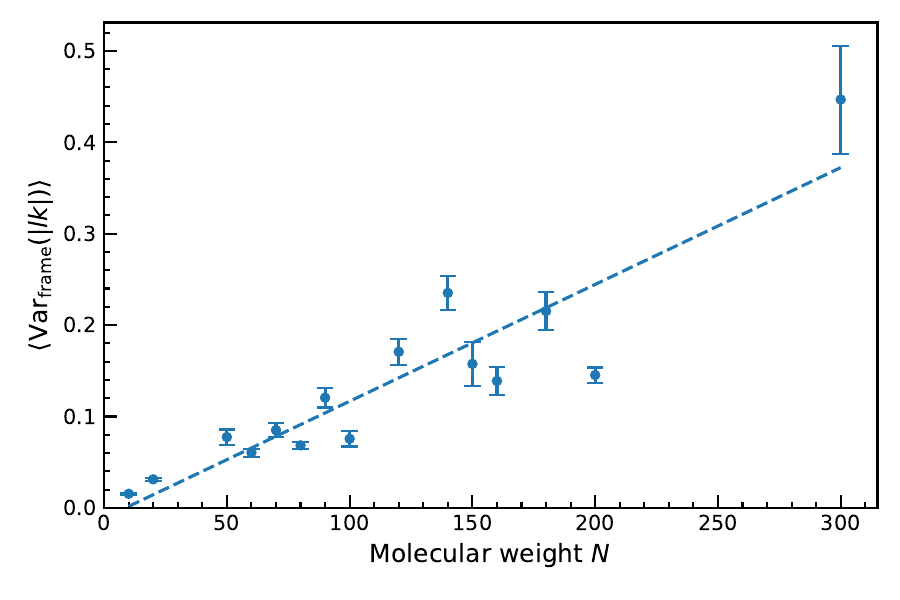}
    \caption{Average variance of $\langle|lk|\rangle$ over all frames as a function of $N$}
    \label{fig:var_lk}
\end{figure}

\begin{figure*}[ht]\centering  (a) \hspace{8cm} (b)\\
\includegraphics[width=0.47\linewidth]{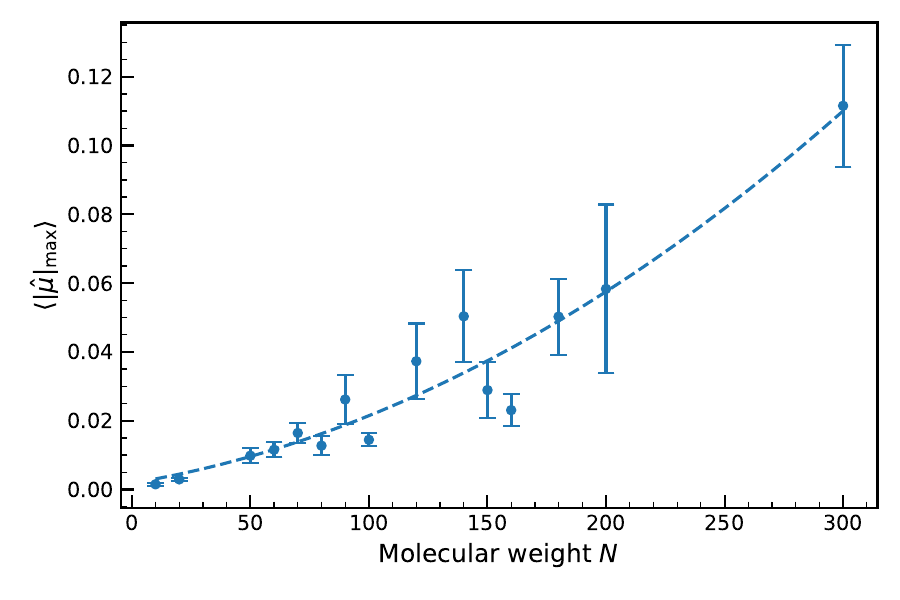}
\includegraphics[width=0.47\linewidth]{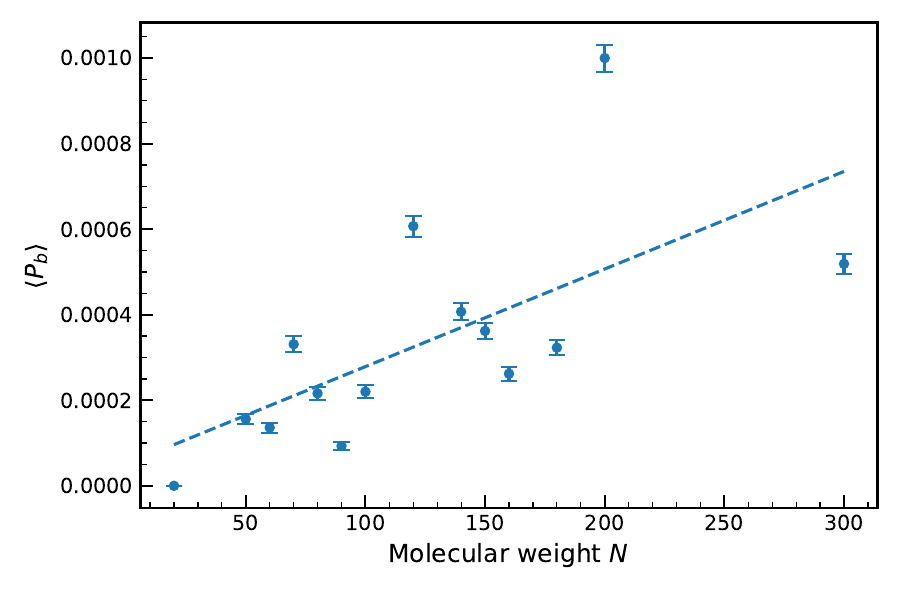}
\caption{(a) Average maximum Milnor measure over 10 frames as a function of chain length $N$. (b) Average probability of a projection of triplets of chains has Brunnian type linking $P_B$ as a function of chain length $N$ over all frame.}   \label{max_mu} 
\end{figure*}
\section{More on Gauss linking integral $\langle|lk|\rangle$ for polymers}
\label{sec:lk}

\begin{figure}
    \centering
    \includegraphics[width=1\linewidth]{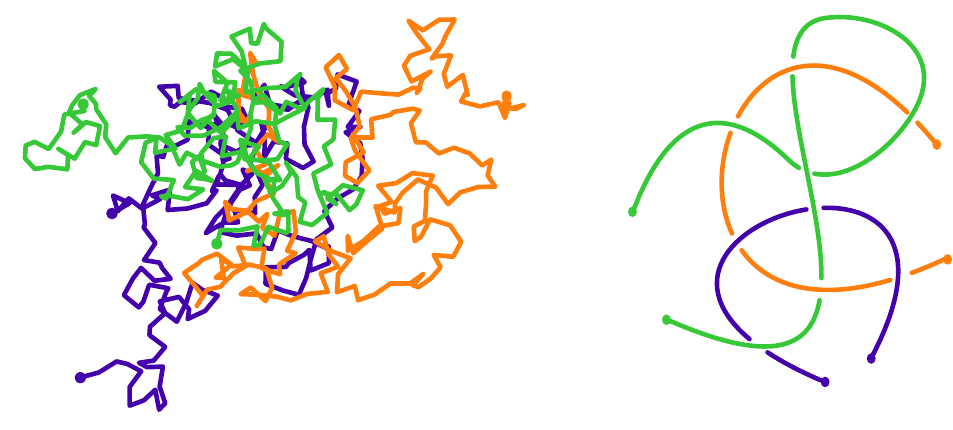}
    \caption{A projection of a triplet of polymer chains with $N=200$ with $\hat{\mu}=-1$, indicating that the projected linkoid contains linking of ``Brunnian kind"}
    \label{fig:N_200_example}
\end{figure}
To quantify the diversity of accessible topologies, we consider three complementary measures for each molecular weight, $N$, based on the number, $\nu$, of distinct knotoid Jones polynomials generated by a polymer chain: The first is the mean diversity per chain, $\bar{\nu}$, which characterizes the typical diversity sampled by any individual polymer with molecular weight, $N$. The second is the maximum diversity within a frame, $\nu_{\max}$, corresponding to the most topologically diverse chain among the $100$ chains in the frame. The third is the frame diversity, $\nu_{\mathrm{frame}} = \left| \bigcup_{i=1}^{100} V_i \right|$, where $V_i$ is the set of distinct knotoid Jones polynomials sampled by the $i^{th}$ chain in the frame. This quantity measures the total knotoid diversity present collectively within a frame. In Fig. \ref{fig:topo_diversity_knotoids_3meas}, the growth of $\bar{\nu}$ (as $0.041 \times N^{0.91}$ with $R^2$ score $0.927$) shows that individual chains sample a larger variety of knotoid types with growing $N$, while the more rapid increase of $\nu_{\max}$ (as $0.037 \times N^{1.18}$ with $R^2$ score $0.881$) reflects the emergence of rare but highly diverse chain configurations at large $N$. Most notably, $\nu_{\mathrm{frame}}$ grows substantially faster than both $\bar{\nu}$ and $\nu_{\max}$, indicating that different chains within the same frame of polymer melt increasingly sample distinct regions of the knotoid space with growing $N$. To quantify this collective effect, we consider the ratio, $R(N)=\frac{\nu_{\mathrm{frame}}}{\bar{\nu}}$. The increase of $R(N)$ with molecular weight (as $0.22 \times N^{0.78}$ with $R^2$ score $0.854$)  indicates increasing topological heterogeneity within the melt i.e. while individual chains access more topological states at larger $N$, the diversity across the ensemble (a frame of the melt) grows even faster, reflecting greater variation in the knotoid types sampled by different chains.

\subsection{Knot Tightness and Entanglement Localization}
\label{sec:app_knot_tight}

In this Section, we provide additional results on knot tightness and entanglement localization in single chains of the linear polymer melt systems.

In the main paper,  we defined the tightness parameter as $r_N=\frac{N_\kappa}{N}$ where the identified knotted cluster spans $N_\kappa$ contour segments in a chain of total length $N$. In Fig. \ref{fig:knot_tight_tref_length}, we show the average contour length of a chain required to sustain a tight trefoil knot as a function of molecular weight and we see that $N_\kappa \approx 80$ across all $N$.

An analysis of tightness based on $v_2$ of the polymer chains containing tight trefoils is presented in Fig. \ref{fig:v2_tightness_sp}. 
We scan the polymer chain with a growing scanning window in order to detect tight self-entanglement. To reduce the computational cost, we chose equally spaced points from which the sub-chain considered expands and for which we compute $|v_2|$. Over all center points of the scanning windows, we obtain the minimum ratio between the length of sub-chain and the length of the full chain such that $|v_2|$ of the sub-chain reaches $90\%$ of the $|v_2|$ value of the entire polymer chain. In Fig. \ref{fig:v2_tightness_sp}, we show the average minimum ratio of the chains in a melt as a function of molecular weight. Our results show that the ratio decreases, therefore, the self-entanglement becomes more localized. 

In this section, we present results on the variance evolution of the Gauss linking integral of the polymer melts as a function of molecular weight.  

Figure \ref{fig:var_lk} shows the average variance of $\langle|lk|\rangle$ as the molecular weight of the polymer chain system increases. We observe that the variance increases with molecular weight. Unlike single and (less so) triple entanglement metrics, $\langle|v_2|\rangle$ and $\langle|\hat{\mu}|\rangle$, whose variance displays a cross over for $N\leq N_e\approx 90$ and $N\geq N_e$, the increase of variance for $\langle|lk|\rangle$ does not show any change, but grows linearly. 

\section{More on Milnor Measure for Polymers}
\label{sec:more_milnor}


In this section, we present supplementary results on the Milnor triple linking measure of the linear polymer melt systems.


Fig. \ref{max_mu} (a) shows the average maximum $|\hat{\mu}|$  as a function of molecular weight. We notice that the maximum triple linking measure increases in a similar trend as the average value (shown in the main paper). More precisely, it increases from values close to $0$ to approximately $0.112$ for $N=300$. The trend of increase can be fitted by $\sim \mathcal{O}(n^2)$ with quadratic function $f(N)=aN^2+bN+c$ where $a= 8.235\times10^{-7}$ ,$b = 1.135\times10^{-4}$, $c\approx 0.002$, yielding coefficient of determination \(R^2 = 0.921\).

The Milnor measure detects higher order linking that cannot be detected by pairwise (ordered) linking numbers. Open curves in 3-space almost never have linking number exactly equal to zero. To detect such instances, we look at specific projections, where linkoids are defined and for which the linking number can be exactly zero. We say such a projection contains Brunnian kind linking when triple entanglement patterns are detected. We focus on polymer chain triplets for which $30\%$ of projections yield such a Brunnian linkoid. Fig. \ref{max_mu} (b) shows that average probability of Brunninan kind linking $P_B$, with molecular weight. We find that the probability of Brunnian linking is low in general, but nevertheless increases with molecular weight $N$, from a value close to 0 for shorter chains, reaching a maximum at $N=200$ with probability $1\times10^{-3}$. 

Figure \ref{fig:N_200_example} shows an example of Brunnian linking in linear polymer melts. The displayed triplet obtains the maximum $|\hat{\mu}|$ of $0.0975$ out of all triplets that exhibit Brunnian type linking in one projection. The displayed triplet also obtains the maximum probability of obtaining a projection with Burrunian type linking, $P_b$, under the filter, yielding $P_b=0.371$.  In fact, the Jones polynomial of the full three-component diagram is 
\( V(t)=t^{-2}-t^{-1}+4-2t+3t^{2}-2t^{3}+2t^{4}-t^{5} \), further verifying its non-triviality. 

\end{document}